\documentclass[aip,pop,reprint,amsmath,amssymb,superscriptaddress,showkeys,longbibliography]{revtex4-2}
\usepackage[T1]{fontenc}
\usepackage{graphicx,microtype}
\usepackage{booktabs,xcolor}
\usepackage{hyperref}
\hypersetup{
  pdfauthor={Xudong Guo, Huasheng Xie, Jinsong Zhao},
  colorlinks=true,
  linkcolor=blue,
  citecolor=blue,
  urlcolor=blue,
  pdftitle={BO-IVP: A linear initial-value solver for wave dispersion in magnetized plasmas with arbitrary gyrotropic velocity distributions}
}
\newcommand{\vect}[1]{\boldsymbol{#1}}
\newcommand{\ii}{\mathrm{i}}
\newcommand{\dd}{\mathrm{d}}
\newcommand{\Ez}{\widehat{\vect z}}
\DisableLigatures[-]{encoding = T1, family = tt*}
\DeclareRobustCommand{\Ccode}[1]{\texttt{\frenchspacing\detokenize{#1}}}
\newcommand{\norm}[1]{\left\lVert #1\right\rVert}

\newcommand{\Correspondence}{\thanks{Corresponding authors. Email addresses:\protect\newline \href{mailto:huashengxie@gmail.com}{huashengxie@gmail.com} (Huasheng Xie),\protect\newline \href{mailto:zhaojs82@gmail.com}{zhaojs82@gmail.com} (Jinsong Zhao)}}

\begin{document}
\raggedbottom

\title{BO-IVP: A linear initial-value solver for wave dispersion in magnetized plasmas with arbitrary gyrotropic velocity distributions}
\author{Xudong Guo}
\affiliation{\mbox{Purple Mountain Observatory, Chinese Academy of Sciences, Nanjing, China}}
\affiliation{\mbox{University of Science and Technology of China, Hefei, China}}
\author{Huasheng Xie}
\Correspondence
\affiliation{\mbox{Beijing VeloAlpha Technology Co., Ltd., Beijing, China}}
\author{Jinsong Zhao}
\Correspondence
\affiliation{\mbox{Purple Mountain Observatory, Chinese Academy of Sciences, Nanjing, China}}

\begin{abstract}

Determining plasma wave dispersion relations for arbitrary gyrotropic velocity distribution functions (VDFs) without fitting or numerical differentiation remains challenging. To address this issue, we develop BO-IVP, a time-domain solver based on a Lagrangian initial-value formulation of
the linearized Vlasov--Maxwell system. At a fixed wavevector, BO-IVP
evolves particle displacement and velocity perturbations
self-consistently with the electromagnetic fields. The VDFs enter only
as weights in velocity-space integrals, so neither VDF fitting nor
numerical differentiation is required. Instead of solving the dispersion equation, BO-IVP computes the temporal evolution of electromagnetic fields and plasma moments using an efficient implicit scheme based on a Fourier representation of the gyrophase dependence. Multi-channel Hankel dynamic mode decomposition then extracts the complex frequencies and polarizations of coexisting modes, followed by time-step error correction and numerical and physical consistency checks. To assess the accuracy and applicability of BO-IVP, we perform
seven benchmarks covering electrostatic and electromagnetic waves,
electron and ion scales, propagation angles from parallel to
quasi-perpendicular, and analytic, numerically tabulated, and
spacecraft-measured VDFs. BO-IVP identifies both growing and damped
modes, and its results agree well with those of existing dispersion
solvers. BO-IVP therefore complements existing solvers, particularly
for VDFs that are difficult to represent analytically.

\end{abstract}

\maketitle

\section{Introduction}\label{sec:introduction}

Plasmas contain a wide variety of wave modes spanning a broad range of frequencies and spatial scales.\cite{Stix1992,Swanson2003} The theoretically predicted wave modes have often been observed in space and laboratory plasmas,\cite{Briand2009,Gekelman2011} where they play important roles in
plasma heating, particle acceleration, and particle transport.\citep{Kennel1966,Horne2005,Marsch2006LRSP,Zhao2022ApJ} Consequently, the study of plasma waves is a central topic in both space
and laboratory plasma physics. One fundamental problem in plasma wave
studies is to determine the dispersion relation,\cite{Stix1992,Swanson2003} which describes the
relationship between the wave frequency and wavevector for a given wave
mode.

The wave dispersion relations depend strongly on the underlying particle velocity distribution functions (VDFs). The particle VDFs are commonly assumed to follow Maxwellian distributions in idealized plasma models.\cite{Gary1993,Sun2019,Sun2020} However, the VDFs measured in space and laboratory plasmas often exhibit substantial deviations from these idealized distributions and may even be difficult to describe using known analytical functions.\cite{Verniero2022} An important challenge is therefore to determine the dispersion relations of plasma waves in plasmas with arbitrary VDFs.\citep{Verscharen2018ALPS,Klein2025ALPS,Xie2025BOArbitrary} This challenge has motivated the development of numerical dispersion relation solvers over the past four decades, with WHAMP \cite{Ronnmark1982WHAMP} being an early and widely used example.

Prior numerical dispersion relation solvers can  be broadly classified into two categories according to the types of VDFs considered. The first category includes solvers developed for prescribed analytical VDFs, such as Maxwellians (drifting bi-Maxwellian or sums of Maxwellians) and Kappa distributions. Examples include WHAMP,\citep{Ronnmark1982WHAMP} NHDS,\citep{Verscharen2018NHDS} DSHARK,\cite{Astfalk2015DSHARK} KUPDAP,\cite{Sugiyama2015KUPDAP} BO-PDRK,\citep{Xie2016PDRK,Xie2019BO} DIS-K,\cite{Lopez2021DISK} PLUME,\cite{Klein2025PLUME} BO-KM,\cite{Bai2025BOKM} and BO-PBK.\cite{Bai2026BOPBK} The second category includes more general solvers, such as LEOPARD,\cite{Astfalk2017LEOPARD} ALPS,\cite{Verscharen2018ALPS,Klein2025ALPS} and BO-Arbitrary,\cite{Xie2025BOArbitrary} which accommodate arbitrary gyrotropic VDFs.
Solvers in the second category adopt two main numerical methods to determine complex wave frequencies at a given wavevector: iterative root finding \citep{Verscharen2018ALPS,Klein2025ALPS,Astfalk2017LEOPARD} and matrix eigenvalue solving based on orthogonal-basis VDF expansions.\citep{Xie2025BOArbitrary} Both methods have practical limitations. Iterative root-finding methods require initial guesses for the roots, and accurate evaluation of damped modes may require careful fitting or interpolation of the VDFs for analytic continuation. The matrix eigenvalue method implemented in the BO-HH version of BO-Arbitrary relies on orthogonal-basis expansions of the VDFs, which may have limited accuracy in representing heavy-tailed distributions and spacecraft-measured VDFs.\cite{Guo2026ALPSBO} These limitations motivate us to develop an alternative approach that does not require VDF fitting.

Recently, Xie and Zhao \cite{Xie2026Lagrangian} proposed a novel Lagrangian method for investigating Langmuir wave damping in electron plasmas without requiring VDF fitting. Building on this idea, we develop a general numerical solver to extract wave dispersion for plasmas with arbitrary VDFs. Instead of directly solving the dispersion equation, the proposed method
follows the linear temporal evolution of the Vlasov--Maxwell system for
prescribed background VDFs and initial perturbations. We refer to this
method as the initial-value problem (IVP) method, which provides an
alternative to conventional iterative root-finding and matrix-eigenvalue
methods.

In IVP, the linearized Vlasov--Maxwell system evolves at a prescribed wavevector, allowing the wave frequencies and growth/damping rates to be extracted directly from the temporal evolution of the electromagnetic fields and plasma moments. By focusing exclusively on linear dynamics at a given wavevector, IVP is designed to reduce computational costs and mitigate the statistical noise commonly encountered in conventional particle-in-cell (PIC) simulations.\cite{Dawson1983PIC} Moreover, unlike methods that evolve the Vlasov equation on an Eulerian
phase-space grid,\citep{Cheng1976Vlasov} IVP builds on Low's
Lagrangian trajectory formulation,\citep{Low1958Lagrangian} thereby
avoiding the need to explicitly evaluate velocity-space derivatives of
the background VDFs.

The rest of the paper is organized as follows. Section~\ref{sec:equations}
introduces the dimensionless governing equations and Lagrangian formulation.
Section~\ref{sec:numerics} describes the velocity-space discretization,
gyrophase Fourier representation, $O(N_\phi)$ cyclic tridiagonal Schur solver,
mode excitation, and SDIRK2 time-step correction.
Section~\ref{sec:extraction} covers multi-channel Hankel-DMD extraction and
mode validation. Section~\ref{sec:implementation} describes the software
structure, usage, and measured performance. Section~\ref{sec:benchmarks} tests
IVP on seven representative benchmarks spanning analytical, electrostatic,
and tabulated regimes. Section~\ref{sec:discussion} discusses numerical error sources
and how IVP complements frequency-domain solvers, and
Section~\ref{sec:conclusions} concludes the paper. Supporting derivations and
implementation details are given in \ref{app:moments}--\ref{app:signal}.

\section{Physical model and Lagrangian formulation}\label{sec:equations}


IVP reformulates the linearized Vlasov--Maxwell system in terms of the Lagrangian trajectory variables $(\vect\xi_s,\vect u_s)$, such that the equilibrium distribution $F_s$ enters only as a positive integration weight. In this section, we introduce the Lagrangian orbit equations in dimensionless units and couple them to Maxwell's equations.

\subsection{Linearized Vlasov equation}

We consider a spatially homogeneous, collisionless plasma in a uniform
background magnetic field $\vect B_0=B_0\Ez$ ($B_0>0$) with zero
equilibrium electric field ($\vect E_0=\vect 0$). We also consider the gyrotropic
equilibrium distribution, $f_{0s}(v_\parallel,v_\perp)=n_{0s}F_s(v_\parallel,v_\perp)$, where $\int F_s\,\dd^3v=1$. For each species $s$, $q_s$, $m_s$, and $n_{0s}$ denote the charge, mass, and equilibrium number density, respectively.


In IVP, we choose a reference species (typically protons or electrons)
with mass $m_\mathrm{ref}$ and density $n_\mathrm{ref}$ to define the
reference cyclotron frequency, inertial length, and Alfv\'en speed:
\begin{equation}
\begin{gathered}
\Omega_\mathrm{ref}=\frac{eB_0}{m_\mathrm{ref}},\qquad
d_\mathrm{ref}=\frac{c}{\omega_{p,\mathrm{ref}}},\\
v_\mathrm{ref}=\Omega_\mathrm{ref}d_\mathrm{ref}
=\frac{B_0}{\sqrt{\mu_0 n_\mathrm{ref}m_\mathrm{ref}}},
\end{gathered}
\label{eq:units}
\end{equation}
where $e>0$ is the elementary charge and
$\omega_{p,\mathrm{ref}}=\sqrt{n_\mathrm{ref}e^2/(\varepsilon_0 m_\mathrm{ref})}$.
Time, length, velocity, electric field, magnetic perturbation, charge
density, and current density are normalized by $\Omega_\mathrm{ref}^{-1}$,
$d_\mathrm{ref}$, $v_\mathrm{ref}$, $B_0 v_\mathrm{ref}$, $B_0$,
$e n_\mathrm{ref}$, and $e n_\mathrm{ref}v_\mathrm{ref}$, respectively.
Each species $s$ is characterized by the dimensionless parameters
\begin{equation}
\begin{gathered}
\mu_s=\frac{m_s}{m_\mathrm{ref}},\quad
\eta_s=\frac{n_{0s}}{n_\mathrm{ref}},\quad
Z_s=\frac{q_s}{e},\\
\Omega_s=\frac{Z_s}{\mu_s},\quad
C=\frac{c}{v_\mathrm{ref}},
\end{gathered}
\label{eq:species_units}
\end{equation}
where $\Omega_s$ retains the sign of $Z_s$. Unless stated otherwise, all
following equations use these dimensionless units; unit conversions and
plasma-$\beta$ relations are given in \ref{app:moments}.


We consider a single spatial Fourier mode $\exp(\ii\vect k\cdot\vect x)$
with wavevector $\vect k=(k_\perp,0,k_\parallel)=(k\sin\theta,0,k\cos\theta)$,
where $0\le\theta\le\pi/2$. A general perturbation is a superposition of
linear eigenmodes, each of which evolves as
\begin{equation}
\begin{gathered}
\delta a(\vect x,t)=\operatorname{Re}\!\left[\widehat a\,
\exp(\ii\vect k\cdot\vect x+\lambda t)\right],\\
\lambda= -\ii(\omega_r + \ii\gamma),
\end{gathered}
\label{eq:convention}
\end{equation}
where $\widehat a$ is a complex amplitude, $\omega_r$ is the real
frequency, and $\gamma$ is the growth rate. Here, $\gamma>0$ denotes
growth and $\gamma<0$ denotes damping. The wave propagation direction is
determined by the sign of $\omega_r$: $\omega_r>0$ corresponds to
propagation parallel to $\vect B_0$ and $\omega_r<0$ to propagation
antiparallel to $\vect B_0$.


In normalized cylindrical velocity coordinates,
$\vect v_0=(v_\perp\cos\phi,v_\perp\sin\phi,v_\parallel)$, the linearized
Vlasov equation can be written as
\begin{equation}
\begin{aligned}
\mathcal D_{0s}\delta f_s
&\equiv\left(\partial_t+\ii\vect k\cdot\vect v_0-\Omega_s\partial_\phi\right)\delta f_s\\
&=-\Omega_s(\vect E+\vect v_0\times\vect B)\cdot\nabla_{\vect v}f_{0s},
\end{aligned}
\label{eq:linear_vlasov}
\end{equation}
where $\delta f_s=f_s-\eta_s F_s$, $\vect E$ and $\vect B$ denote the
complex Fourier amplitudes of the perturbed electromagnetic fields, respectively. Here,
we have used $(\vect v_0\times\Ez)\cdot\nabla_{\vect v}=-\partial_\phi$.


\subsection{Lagrangian perturbation equations and derivative-free deposition}

Instead of evolving $\delta f_s$ directly via \eqref{eq:linear_vlasov}, IVP
evolves the linearized Lagrangian displacement $\vect\xi_s(\vect v_0,t)$ and
velocity perturbation $\vect u_s(\vect v_0,t)$ of phase-space elements labeled
by their unperturbed velocity $\vect v_0$. 

Defining the unperturbed phase-space
advection operator
\begin{equation}
\mathcal L_s=-\ii\vect k\cdot\vect v_0+\Omega_s\partial_\phi,
\label{eq:L}
\end{equation}
we have $\mathcal D_{0s}=\partial_t-\mathcal L_s$. Thus, the first-order trajectory
equations along the unperturbed gyromotion orbit ($\dd\phi/\dd t=-\Omega_s$) are
\begin{align}
\dot{\vect\xi}_s&=\mathcal L_s\vect\xi_s+\vect u_s,\label{eq:xi}\\
\dot{\vect u}_s&=\mathcal L_s\vect u_s+
\Omega_s\left(\vect u_s\times\Ez+\vect E+\vect v_0\times\vect B\right),
\label{eq:u}
\end{align}
where overdots denote $\partial/\partial t$ at fixed $(v_\parallel,v_\perp,\phi)$.

 Conservation of particle number in phase space relates $(\vect\xi_s,\vect u_s)$
to the Eulerian perturbation $\delta f_s$ through the first-order relation
\citep{Low1958Lagrangian}
\begin{equation}
\delta f_s=-\ii\vect k\cdot(f_{0s}\vect\xi_s)
-\nabla_{\vect v}\cdot(f_{0s}\vect u_s).
\label{eq:pushforward}
\end{equation}
Because Lorentz motion preserves phase-space volume and
$\partial_\phi f_{0s}=0$, any solution of \eqref{eq:xi}--\eqref{eq:u}
satisfies the linearized Vlasov equation \eqref{eq:linear_vlasov}
through \eqref{eq:pushforward} (proof in \ref{app:consistency}).
For arbitrary tabulated VDFs, the key point is that, with the spatial
compression $c_s=-\ii\vect k\cdot\vect\xi_s$, taking the zeroth and first
velocity moments of \eqref{eq:pushforward} and integrating by parts
(assuming $f_{0s}$ vanishes at the velocity boundaries) gives the exact
density and current moments
\begin{equation}
\begin{aligned}
\delta n_s&=\eta_s\int F_s c_s\,\dd^3v,\\
\vect J_s&=Z_s\eta_s\int F_s\left(\vect u_s+\vect v_0 c_s\right)\dd^3v,
\end{aligned}
\label{eq:moments}
\end{equation}
where $\vect v_0 c_s$ is the current due to the spatial redistribution of
particles carrying background velocity $\vect v_0$. Equation~\eqref{eq:moments}
uses $F_s$ only as a nonnegative integration weight, so IVP never
constructs $\delta f_s$ or evaluates $\nabla_{\vect v}F_s$.

\subsection{Maxwell equations}

Summing over species gives the total charge density
$\rho=\sum_s Z_s\delta n_s$ and total current $\vect J=\sum_s\vect J_s$,
which are the sources in the normalized Maxwell equations
\begin{equation}
\dot{\vect E}=C^2\left(\ii\vect k\times\vect B-\vect J\right),\qquad
\dot{\vect B}=-\ii\vect k\times\vect E.
\label{eq:maxwell}
\end{equation}
We retain the displacement current so that the same equations describe
both low- and high-frequency electromagnetic waves.
Because the moments \eqref{eq:moments} satisfy charge continuity,
$\dot\rho+\ii\vect k\cdot\vect J=0$, the divergence constraints
$\ii\vect k\cdot\vect E-C^2\rho=0$ and $\vect k\cdot\vect B=0$ remain
satisfied in time if they hold initially (see \ref{app:consistency}).


\section{Numerical implementation}
\label{sec:numerics}

\begin{figure*}[!tp]
\centering
\includegraphics[width=6.68in]{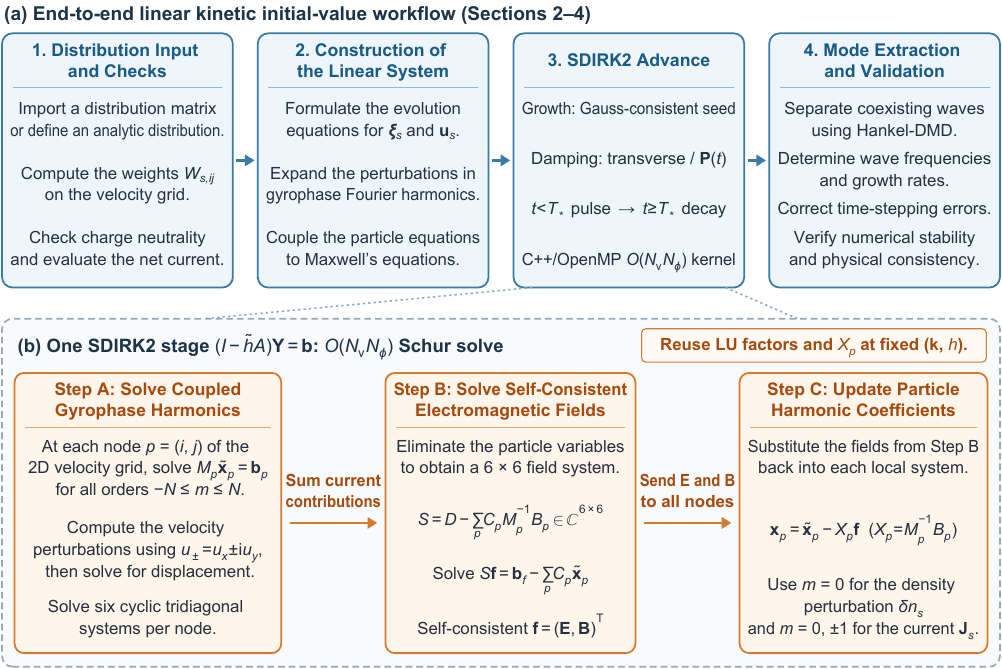}
\caption{
The numerical implementation of IVP.
(a)~End-to-end four-stage workflow spanning
Sections~\ref{sec:equations}--\ref{sec:extraction}: positive-weight velocity
discretization without $\nabla_{\vect v}F_s$, direct gyrophase Fourier
representation, implicit SDIRK2 time integration, and multi-channel Hankel-DMD
extraction with physical Maxwell checks.
(b)~Detailed breakdown of one implicit SDIRK2 stage
$(I-\tilde h A)\vect Y=\vect b$ (Section~\ref{sec:schur}): independent
$O(N_\phi)$ circular-decoupled cyclic tridiagonal solves per velocity node $p$
(Step~A), exact $6\times 6$ field Schur complement solve (Step~B), and local
back-substitution with direct $|m|\le 1$ moment deposition (Step~C). All
tridiagonal factors, $X_p=M_p^{-1}B_p$, and the $6\times 6$ LU factorization of
$S$ are precomputed once per $(\vect k,h)$.}
\label{fig:architecture}
\end{figure*}

The numerical implementation of IVP consists of three steps (Fig.~\ref{fig:architecture}): (i)~velocity-space discretization in $(v_\parallel,v_\perp)$ with fixed positive quadrature weights; (ii)~direct representation of the gyrophase dependence in Fourier harmonics $m\in[-N,N]$ without per-step FFTs; and (iii)~implicit time integration using SDIRK2, with the particle variables eliminated to obtain a $6\times 6$ field Schur complement.


\subsection{Distribution input and velocity-space discretization}\label{sec:velocity-grid}

For each kinetic species $s$, the gyrotropic equilibrium distribution
$F_s(v_\parallel,v_\perp)$ can be specified analytically or imported as a
two-dimensional array. In both cases, IVP assigns a weight $W_{s,ij}$ to
each node $(v_{\parallel i},v_{\perp j})$ of the
$n_{\parallel s}\times n_{\perp s}$ velocity grid.


On a rectangular grid, IVP multiplies $F_{s,ij}$ by the cell volume in
velocity space. The factor $2\pi v_{\perp j}$ is part of this volume and
is excluded from the input array. Normalizing the weights gives
\begin{equation}
\begin{gathered}
\widetilde W_{s,ij}=2\pi F_{s,ij}v_{\perp j}\Delta v_{\parallel i}\Delta v_{\perp j},
\\
W_{s,ij}=\frac{\widetilde W_{s,ij}}{\sum_{i,j}\widetilde W_{s,ij}},
\quad
\sum_{i,j}W_{s,ij}=1.
\end{gathered}
\label{eq:weights}
\end{equation}

For other numerical integration methods, the weights are calculated
according to the chosen quadrature rule. Since each weight represents a
fixed fraction of particles in the equilibrium distribution, it is
calculated only once at initialization. During time integration, the
particle displacement and velocity perturbations evolve, while the
particle weights remain unchanged.

IVP evaluates the integrals in Eq.~\eqref{eq:moments} as weighted sums over the grid,
\begin{equation}
\begin{aligned}
\delta n_s&=\eta_s\sum_{i,j}W_{s,ij}\langle c_s\rangle_{ij},\\
\vect J_s&=Z_s\eta_s\sum_{i,j}W_{s,ij}\langle\vect u_s+\vect v_0 c_s\rangle_{ij}.
\end{aligned}
\label{eq:discrete_moments}
\end{equation}
Here $\langle a\rangle_{ij}=(2\pi)^{-1}\int_0^{2\pi}a_{ij}(\phi)\,\dd\phi$
is the gyrophase average at node $(i,j)$.


\subsection{Direct gyrophase Fourier representation}\label{sec:gyrophase-harmonics}

In Eq.~\eqref{eq:discrete_moments}, the particle displacement $\vect\xi_s$
contributes to both the density and current perturbations through
$c_s=-\ii\vect k\cdot\vect\xi_s$. The current also depends on the velocity
perturbation $\vect u_s$. To evaluate these moments at each time step,
IVP advances $\vect\xi_s$ and $\vect u_s$ according to
Eqs.~\eqref{eq:xi} and~\eqref{eq:u}.

At a velocity node $p=(i,j)$, let $a$ denote any Cartesian component of
$\vect\xi_s$ or $\vect u_s$. Its Fourier expansion in the gyrophase $\phi$ is
\begin{equation}
a(\phi,t)=\sum_{m=-N}^{N}a_m(t)e^{\ii m\phi},
\label{eq:fourier}
\end{equation}
where $N$ is the highest retained harmonic order. IVP uses the
$N_\phi=2N+1$ coefficients directly for time integration and moment
evaluation, so no Fourier transforms are needed at each time step.

Averaging over $\phi$ selects the zeroth Fourier coefficient. For the
current in Eq.~\eqref{eq:discrete_moments}, this requires the zeroth
coefficient of the product $\vect v_0 c_s$.

The parallel component $v_\parallel$ of the unperturbed velocity is
independent of $\phi$. Its perpendicular components $v_\perp\cos\phi$
and $v_\perp\sin\phi$ are linear combinations of $e^{\ii\phi}$ and
$e^{-\ii\phi}$. The only harmonics of $\vect v_0$ are therefore
\[
(\vect v_0)_0=(0,0,v_\parallel)^\mathsf{T},\qquad
(\vect v_0)_{\pm1}=\tfrac{1}{2}v_\perp(1,\mp\ii,0)^\mathsf{T}.
\]
In the product $\vect v_0 c_s$, only pairs of harmonics whose indices
sum to zero survive averaging. For example, $e^{\ii\phi}e^{-\ii\phi}=1$. With $c_{s,m}=-\ii\vect k\cdot\vect\xi_{s,m}$,
the two averages in Eq.~\eqref{eq:discrete_moments} are
\[
\langle c_s\rangle=c_{s,0},\qquad
\langle\vect u_s+\vect v_0 c_s\rangle
=\vect u_{s,0}+\sum_{m=-1}^{1}(\vect v_0)_m c_{s,-m}.
\]

To determine how these low-order coefficients evolve, we return to
Eqs.~\eqref{eq:xi} and~\eqref{eq:u}. Both contain the advection operator
$\mathcal L_s$ defined in Eq.~\eqref{eq:L}. For
$\vect k=(k_\perp,0,k_\parallel)$, we have
$\vect k\cdot\vect v_0=k_\parallel v_\parallel+k_\perp v_\perp\cos\phi$.
Differentiating $a$ with respect to $\phi$ multiplies each coefficient
$a_m$ by $\ii m$. In $a\cos\phi$, the coefficient at order $m$ is the
average of $a_{m-1}$ and $a_{m+1}$. Hence
\begin{equation}
\begin{aligned}
(\mathcal L_s a)_m&=\ii(m\Omega_s-k_\parallel v_\parallel)a_m\\
&\quad{}-\frac{\ii k_\perp v_\perp}{2}\left(a_{m-1}+a_{m+1}\right).
\end{aligned}
\label{eq:harmonics}
\end{equation}
The particle equations for each retained harmonic are then
\[
\begin{aligned}
\dot{\vect\xi}_{s,m}&=(\mathcal L_s\vect\xi_s)_m+\vect u_{s,m},\\
\dot{\vect u}_{s,m}&=(\mathcal L_s\vect u_s)_m+
\Omega_s\left(\vect u_{s,m}\times\Ez+\delta_{m0}\vect E
+(\vect v_0)_m\times\vect B\right),
\end{aligned}
\]
where $\delta_{m0}$ equals one for $m=0$ and zero otherwise.

For oblique propagation, Eq.~\eqref{eq:harmonics} couples neighboring
harmonics. For instance, when $N\ge2$, the evolution of $a_1$ depends
on $a_2$. Higher harmonics can thus affect the current indirectly.
For parallel propagation, $k_\perp=0$ and this coupling vanishes.

IVP uses cyclic indexing ($a_{N+1}=a_{-N}$ and $a_{-N-1}=a_N$), as in
Fourier collocation on $N_\phi$ equally spaced gyrophases. In
Section~\ref{sec:schur}, we use the resulting cyclic tridiagonal structure
to advance the particle perturbations together with the electromagnetic
fields governed by Eq.~\eqref{eq:maxwell}.

\subsection{Implicit SDIRK2 integration and Schur-complement solver}\label{sec:schur}

At each velocity node $p$, let $\vect x_p$ denote the $6N_\phi$ Fourier
coefficients of the particle displacement and velocity perturbations, and let
$\vect f=(\vect E,\vect B)^\mathsf{T}$ denote the six electromagnetic field
components. Combining all $N_\mathrm{v}$ velocity nodes across kinetic species
with the discrete current~\eqref{eq:discrete_moments} and Maxwell's
equations~\eqref{eq:maxwell}, the unforced equations at fixed $\vect k$ form a
single linear system $\dot{\vect y}=A(\vect k)\vect y$ for
$\vect y=(\vect x_1,\ldots,\vect x_{N_\mathrm{v}},\vect f)^\mathsf{T}$.

An explicit scheme would require the time step $h=\Delta t$ to be smaller than
the fastest plasma timescales (light waves, electron gyromotion, and fast
parallel streaming), even when simulating much slower ion-scale waves. To avoid
this limit, IVP uses a two-stage, second-order, L-stable implicit Runge--Kutta
scheme (SDIRK2),\cite{Alexander1977DIRK} which allows $h$ to be chosen for the
wave of interest while smoothly damping unresolved high-frequency motions.
From the known state $\vect y_n$ at time $t_n$, one step $h$
computes an intermediate state $\vect Y_1$ at $t_n+ah$ and the new state
$\vect y_{n+1}=\vect Y_2$ at $t_{n+1}=t_n+h$, with $a=1-1/\sqrt{2}$:
\[
\begin{aligned}
\vect Y_1&=\vect y_n+ahA\vect Y_1,\\
\vect Y_2&=\vect y_n+(1-a)hA\vect Y_1+ahA\vect Y_2.
\end{aligned}
\]
Replacing $ahA\vect Y_1$ in the second equation by $\vect Y_1-\vect y_n$, and
setting $\tilde h=ah$ and $r=(1-a)/a$, both stages take the same form:
\begin{equation}
\begin{aligned}
(I-\tilde h A)\vect Y_1&=\vect y_n,\\
(I-\tilde h A)\vect Y_2&=(1-r)\vect y_n+r\vect Y_1,\qquad \vect y_{n+1}=\vect Y_2.
\end{aligned}
\label{eq:sdirk}
\end{equation}

Both stages solve $(I-\tilde h A)\vect Y=\vect b$ for the unknown state
$\vect Y$ from a known right-hand side $\vect b$. Because the new particle
states depend on the new fields and the new fields depend on the particle
currents, this system couples all $6N_\mathrm{v}N_\phi+6$ unknowns and is too
large to solve directly. Instead, IVP solves each stage in
$O(N_\mathrm{v}N_\phi)$ operations [Fig.~\ref{fig:architecture}(b)] in two steps
of decoupling and back-substitution: first separating the fields from the
particles, and second separating velocity and displacement at each node.

\smallskip\noindent\textit{1. Separating fields from particles (field Schur complement).}
We write the unknown vector $\vect Y$ as
$(\vect x_1,\ldots,\vect x_{N_\mathrm{v}},\vect f)^\mathsf{T}$ and split the
known right-hand side $\vect b$ in the same order into
$(\vect b_1,\ldots,\vect b_{N_\mathrm{v}},\vect b_f)^\mathsf{T}$. In a
collisionless linear plasma, particles at different velocity nodes do not
interact directly; they couple only through the shared electromagnetic fields
$\vect f$. Moving $\tilde h$ times the right-hand sides of the particle and
Maxwell equations to the left-hand side, $(I-\tilde h A)\vect Y=\vect b$ takes
the block form
\begin{equation}
\begin{pmatrix}
M_1 & & & B_1\\
& \ddots & & \vdots\\
& & M_{N_\mathrm{v}} & B_{N_\mathrm{v}}\\
C_1 & \cdots & C_{N_\mathrm{v}} & D
\end{pmatrix}
\begin{pmatrix}
\vect x_1\\ \vdots\\ \vect x_{N_\mathrm{v}}\\ \vect f
\end{pmatrix}
=
\begin{pmatrix}
\vect b_1\\ \vdots\\ \vect b_{N_\mathrm{v}}\\ \vect b_f
\end{pmatrix}.
\label{eq:block_arrow}
\end{equation}
Here the first $N_\mathrm{v}$ rows are the particle equations from
Section~\ref{sec:gyrophase-harmonics} and the bottom row is Maxwell's
equations~\eqref{eq:maxwell}: $M_p$ describes node $p$'s own streaming and
gyromotion in the background field $\vect B_0$ [written out in
Eq.~\eqref{eq:Mp_matrix} below]; $B_p$ describes the Lorentz force from the
perturbed fields $\vect f$ on the particle velocity; $C_p$ supplies node $p$'s
current contribution from Eq.~\eqref{eq:discrete_moments} to Amp\`ere's law; and
$D$ contains the vacuum curl terms of $\vect E$ and $\vect B$ in Maxwell's
equations.

From the $p$th row, $M_p\vect x_p+B_p\vect f=\vect b_p$, we express $\vect x_p$
in terms of the unknown fields $\vect f$:
\[
\begin{gathered}
\vect x_p=\tilde{\vect x}_p-X_p\vect f,\\
\tilde{\vect x}_p=M_p^{-1}\vect b_p,\quad
X_p=M_p^{-1}B_p\in\mathbb C^{6N_\phi\times 6}.
\end{gathered}
\]
Here $\tilde{\vect x}_p$ is the motion the particles would follow if no
perturbed fields acted during this stage [Step~A in
Fig.~\ref{fig:architecture}(b)], and $-X_p\vect f$ is the extra motion driven by
$\vect f$ (each column of $X_p$ gives the response to a unit component of
$\vect E$ or $\vect B$). Substituting $\vect x_p=\tilde{\vect x}_p-X_p\vect f$
into the bottom row of Eq.~\eqref{eq:block_arrow},
$\sum_p C_p\vect x_p+D\vect f=\vect b_f$, eliminates all particle variables and
leaves a $6\times 6$ equation for the fields alone (Step~B):
\begin{equation}
S\vect f=\vect b_f-\sum_p C_p\tilde{\vect x}_p,\quad
S=D-\sum_p C_pX_p\in\mathbb C^{6\times 6}.
\label{eq:schur}
\end{equation}
The Schur-complement matrix $S$ combines vacuum wave propagation ($D$) with the
plasma currents induced by the fields ($-\sum_p C_pX_p$), while the right-hand
side subtracts the current carried by $\tilde{\vect x}_p$. Once the six field
components $\vect f$ are found from Eq.~\eqref{eq:schur}, we substitute
$\vect f$ back into $\vect x_p=\tilde{\vect x}_p-X_p\vect f$ to update the
particles at every node (Step~C).

\smallskip\noindent\textit{2. Separating velocity and displacement inside $M_p$.}
Finding $\tilde{\vect x}_p=M_p^{-1}\vect b_p$ in Step~A (and precomputing the
six columns of $X_p=M_p^{-1}B_p$) requires solving $M_p\tilde{\vect x}_p=\vect b_p$
at each node $p$. Writing $\tilde{\vect x}_p$ and $\vect b_p$ out in terms of
their six Cartesian component vectors (each of length $N_\phi$) and setting
$L_p=I-\tilde h\mathcal L_s$, Eqs.~\eqref{eq:xi}, \eqref{eq:u},
and~\eqref{eq:harmonics} give
\begin{equation}
\setlength{\arraycolsep}{3pt}
\begin{pmatrix}
L_p & 0 & 0 & -\tilde h I & 0 & 0\\
0 & L_p & 0 & 0 & -\tilde h I & 0\\
0 & 0 & L_p & 0 & 0 & -\tilde h I\\
0 & 0 & 0 & L_p & -\tilde h\Omega_s I & 0\\
0 & 0 & 0 & \tilde h\Omega_s I & L_p & 0\\
0 & 0 & 0 & 0 & 0 & L_p
\end{pmatrix}
\begin{pmatrix}
\tilde{\vect\xi}_x\\
\tilde{\vect\xi}_y\\
\tilde{\vect\xi}_z\\
\tilde{\vect u}_x\\
\tilde{\vect u}_y\\
\tilde{\vect u}_z
\end{pmatrix}
=
\begin{pmatrix}
\vect b_{\xi,x}\\
\vect b_{\xi,y}\\
\vect b_{\xi,z}\\
\vect b_{u,x}\\
\vect b_{u,y}\\
\vect b_{u,z}
\end{pmatrix},
\label{eq:Mp_matrix}
\end{equation}
where $L_p$ ($N\ge 1$) is the $N_\phi\times N_\phi$ cyclic tridiagonal matrix
\begin{equation}
\begin{gathered}
L_p=
\begin{pmatrix}
d_{-N} & c_\perp & & & c_\perp\\
c_\perp & d_{-N+1} & c_\perp & &\\
& \ddots & \ddots & \ddots &\\
& & c_\perp & d_{N-1} & c_\perp\\
c_\perp & & & c_\perp & d_N
\end{pmatrix},\\
\begin{aligned}
d_m &= 1+\ii\tilde h(k_\parallel v_\parallel-m\Omega_s),\\
c_\perp &= \tfrac{1}{2}\ii\tilde h k_\perp v_\perp.
\end{aligned}
\end{gathered}
\label{eq:Ls_matrix}
\end{equation}
We solve Eq.~\eqref{eq:Mp_matrix} from bottom to top. Because acceleration
depends on velocity but not on displacement, the bottom three rows contain only
the velocities $(\tilde{\vect u}_x,\tilde{\vect u}_y,\tilde{\vect u}_z)$: the
sixth row gives $\tilde{\vect u}_z$ directly, while gyromotion around
$\vect B_0=B_0\Ez$ couples $\tilde{\vect u}_x$ and $\tilde{\vect u}_y$ in the
fourth and fifth rows. Combining those two rows into right- and left-hand
circular velocities $\tilde{\vect u}_\pm=\tilde{\vect u}_x\pm\ii\tilde{\vect u}_y$
decouples them as well:
\[
L_p\tilde{\vect u}_z=\vect b_{u,z},\qquad
(L_p\pm\ii\tilde h\Omega_s I)\tilde{\vect u}_\pm=\vect b_{u,x}\pm\ii\vect b_{u,y},
\]
where $\pm\ii\tilde h\Omega_s I$ only shifts the diagonal entries $d_m$ of $L_p$
by $\pm\ii\tilde h\Omega_s$. Once $\tilde{\vect u}_z$ and $\tilde{\vect u}_\pm$
are solved, we recover
$\tilde{\vect u}_x=\tfrac{1}{2}(\tilde{\vect u}_++\tilde{\vect u}_-)$ and
$\tilde{\vect u}_y=-\tfrac{\ii}{2}(\tilde{\vect u}_+-\tilde{\vect u}_-)$, and
substitute them into the top three rows of Eq.~\eqref{eq:Mp_matrix} to obtain
the displacements:
\[
L_p\tilde{\vect\xi}_\alpha=\vect b_{\xi,\alpha}+\tilde h\tilde{\vect u}_\alpha,
\qquad \alpha=x,y,z.
\]
Solving $M_p\tilde{\vect x}_p=\vect b_p$ thus reduces to six
$N_\phi\times N_\phi$ systems involving only three matrices ($L_p$ and
$L_p\pm\ii\tilde h\Omega_s I$). For parallel propagation ($k_\perp=0$),
$c_\perp=0$ and each solve is a simple division; for oblique propagation
($k_\perp\ne 0$), each cyclic tridiagonal solve takes $O(N_\phi)$ operations via
tridiagonal elimination with a Sherman--Morrison corner update.\cite{Sherman1950}

For fixed $(\vect k,h)$, $M_p$, $X_p$, and $S$ remain constant in time, so IVP
precomputes the three tridiagonal solvers and $X_p$ at every node, along with
the $6\times 6$ LU factors of $S$, once at initialization. Each step then costs
$O(N_\mathrm{v}N_\phi)$ operations in parallel across nodes and preserves
discrete charge continuity and Gauss's law. External pulses for damped modes
modify only $\vect b_f$, and finite-step frequency and rate errors are removed
analytically in Section~\ref{sec:source_and_rates}.

\subsection{Mode excitation and SDIRK2 time-step correction}\label{sec:source_and_rates}

\noindent\textit{Mode excitation.}
To excite growing modes, IVP introduces a small initial perturbation
and lets the system evolve freely. For damped modes, IVP drives the plasma
over $0<t<T_*$ ($T_*=32\,\Omega_\mathrm{ref}^{-1}$ by default) with a
finite-duration pulse---either a transverse current or an external longitudinal
electric field that leaves zero external charge once switched off (see
\ref{app:timeintegration})---and measures the frequency and damping rate from
the unforced free decay ($t>T_*$). IVP selects the pulse frequency and
polarization from a solution at a nearby wavenumber, user input, or a
cold-plasma estimate with a standard wave polarization. Because a finite pulse
spans a band of frequencies, an exact match to the mode frequency is
unnecessary. When scanning across wavenumbers, IVP can also switch
automatically between unforced growth and pulsed free decay by extrapolating
from neighboring solutions, tracing a dispersion branch continuously across
marginal stability.

\smallskip\noindent\textit{Time-step correction.}
Over one time step $h$, the exact linear evolution of a single wave mode
multiplies its amplitude by $\exp(h\lambda_\mathrm{op})$, whereas SDIRK2
multiplies it by the factor $R(z)$ ($z=h\lambda_\mathrm{op}$). Consequently,
the apparent rate $\lambda_\mathrm{time}$ measured from the time series differs
slightly from the true continuous-time rate $\lambda_\mathrm{op}$ via
\begin{equation}
e^{h\lambda_\mathrm{time}}=R(z)=\frac{1+(1-2a)z}{(1-az)^2},\qquad z=h\lambda_\mathrm{op},
\label{eq:R_main}
\end{equation}
introducing an $O(h^2)$ frequency/phase shift and, for purely oscillatory modes,
an $O(h^3)$ artificial numerical damping. For well-resolved modes ($|z|\le 0.5$
and frequencies well below the Nyquist limit), IVP solves the quadratic
equation~\eqref{eq:R_main} analytically for $z$ and selects the small-$|z|$
physical root to recover $\lambda_\mathrm{op}=z/h=\gamma_\mathrm{op}-\ii\omega_\mathrm{op}$.
Both raw and SDIRK2-corrected rates are stored separately. This correction
removes the finite time-step error, while convergence with respect to
velocity-grid and harmonic resolution must be checked independently.

\section{Mode extraction and validation}\label{sec:extraction}


IVP determines the complex frequencies and polarizations of linear wave modes directly from the time series of electromagnetic fields and plasma moments, without reference roots from external dispersion solvers. To separate coexisting modes, IVP applies multi-channel Hankel dynamic mode decomposition (Hankel-DMD). The extracted modes are then validated through numerical repeatability tests and frequency-domain Maxwell and continuity checks.

\subsection{Multi-channel Hankel-DMD}

During linear growth or unforced free decay, the simulated signals are a
superposition of exponential wave modes,
$\vect q(t)\simeq\sum_j\vect a_j\exp[\lambda_{\mathrm{time},j}(t-t_0)]$ with
$\lambda_{\mathrm{time},j}=\gamma_{\mathrm{time},j}-\ii\omega_{\mathrm{time},j}$.
Standard Fourier transforms assume $\gamma=0$ and cannot easily separate
overlapping growing or damped modes. Hankel-DMD extracts both the complex rates
$\lambda_{\mathrm{time},j}$ and the mode amplitudes $\vect a_j$ directly from
the time series.

Rather than fitting a single scalar field, IVP stacks the main macroscopic
observables---$\vect E(t)$, $\vect B(t)$, $\vect J(t)$, and species density
perturbations $\delta n_s(t)$---into one vector $\vect q(t_n)$, normalizing
each channel by its root-mean-square amplitude over the fitting interval so
that weaker components are not masked. This multi-channel state captures both
electrostatic and electromagnetic polarizations simultaneously.

Over one sampling step $\Delta t_\mathrm{sample}$, each eigenmode simply
multiplies by a complex factor
$\mu_j=\exp(\lambda_{\mathrm{time},j}\Delta t_\mathrm{sample})$. To distinguish
coexisting modes (such as $\pm\omega_r$ counter-propagating waves or closely
spaced multi-species branches), IVP stacks time-delayed snapshots of $\vect q$
into a data matrix $H_0$ and forms a one-step-shifted matrix $H_1$
(see \ref{app:signal}), so that advancing one step corresponds to a linear map
$H_1\approx M H_0$. Projecting onto the leading $r_\mathrm{svd}$ singular
vectors of $H_0$ ($H_0\approx U_{r_\mathrm{svd}}\Sigma_{r_\mathrm{svd}}
V_{r_\mathrm{svd}}^\dagger$) filters out low-amplitude noise and yields a small
$r_\mathrm{svd}\times r_\mathrm{svd}$ propagation matrix $\widetilde M$, whose
eigenvalues $\mu_j$ ($j=1,\ldots,r_\mathrm{svd}$) give the sampled complex
rates:
\begin{equation}
\begin{aligned}
\widetilde M&=U_{r_\mathrm{svd}}^\dagger H_1 V_{r_\mathrm{svd}}\Sigma_{r_\mathrm{svd}}^{-1},\\
\lambda_{\mathrm{time},j}&=\frac{\operatorname{Log}\mu_j}{\Delta t_\mathrm{sample}}
=\gamma_{\mathrm{time},j}-\ii\omega_{\mathrm{time},j}.
\end{aligned}
\label{eq:dmd_main}
\end{equation}
With $\{\lambda_{\mathrm{time},j}\}$ fixed, IVP fits the complex mode
amplitudes $\vect a_j$ across all physical channels by linear least squares
over the first $80\%$ of each time window, and evaluates how accurately the
fitted modes predict the remaining $20\%$.

\subsection{Mode validation and selection}

Mode extraction from a single time window can be affected by early transients or velocity-grid recurrence. IVP therefore performs a series of numerical and physical checks to validate each candidate mode.

To assess numerical repeatability, each time series is analyzed across multiple time windows and SVD rank cutoffs (see \ref{app:signal}), using overlapping windows for growing modes and paired early and late free-decay intervals for damped modes. Modes are matched across windows and ranks. The default acceptance criteria require consistent frequencies, growth/damping rates, and a polarization overlap of $P\ge 0.95$ (defined in \eqref{eq:pol_overlap}) across at least two windows, with a training fit error of $\le 1\%$ and a held-out prediction error of $\le 2\%$.

To verify physical consistency, IVP uses the continuous-time rate $\lambda=\lambda_\mathrm{op}$ and the extracted complex mode amplitudes $(\vect E,\vect B,\vect J_\mathrm{obs},\rho_\mathrm{obs})$ to check the four frequency-domain Maxwell equations and the charge continuity equation:
\begin{equation}
\begin{gathered}
\lambda\vect E=C^2(\ii\vect k\times\vect B-\vect J_\mathrm{obs}),\quad
\lambda\vect B=-\ii\vect k\times\vect E,\\
\ii\vect k\cdot\vect E=C^2\rho_\mathrm{obs},\quad
\vect k\cdot\vect B=0,\\
\lambda\rho_\mathrm{obs}+\ii\vect k\cdot\vect J_\mathrm{obs}=0.
\end{gathered}
\label{eq:observed_maxwell}
\end{equation}
The consistency of each equation is evaluated using a normalized residual, for example, the residual of Amp\`ere's law:
\begin{equation}
r_A=\frac{\norm{C^2(\ii\vect k\times\vect B-\vect J_\mathrm{obs})-\lambda\vect E}}
{\norm{C^2(\ii\vect k\times\vect B-\vect J_\mathrm{obs})}+|\lambda|\norm{\vect E}},
\label{eq:residual}
\end{equation}
with a default tolerance of $10^{-3}$ and additional cancellation diagnostics. An optional independent kinetic-response check is also available but is disabled by default due to its computational cost.

When a specific wave family is requested, the accepted modes are further screened by frequency band and transverse electric-field handedness, while all accepted modes are retained for inspection. Modes with small absolute growth or damping rates ($|\gamma_\mathrm{op}|<10^{-4}\Omega_\mathrm{ref}$ by default) are classified as near-neutral ($\gamma_\mathrm{display}=0$), while both raw and SDIRK2-corrected rates are preserved.

\section{Software structure, usage, and performance}\label{sec:implementation}

\subsection{Code structure and user interfaces}

IVP is organized into three layers so that time stepping runs at compiled C++
speed while everyday use requires no programming: (i) a C++17/OpenMP core
(built via CMake) that executes the implicit SDIRK2 Schur solver of
Section~\ref{sec:schur} across CPU threads; (ii) a Python layer that constructs
analytical or tabulated velocity grids and performs the Hankel-DMD mode
extraction and Maxwell checks of Section~\ref{sec:extraction}; and (iii) two
user frontends---a command-line launcher (\Ccode{bo-ivp}) on Linux or Windows
Subsystem for Linux (WSL), and an optional Windows graphical interface
(\Ccode{BO-IVP.exe}) for form-based parameter entry and dispersion plotting.

\subsection{Input/output format and command-line workflow}

A run or wavenumber scan is specified in a plain-text input file (\Ccode{CASE.in})
with blocks for scanned wavevectors (\Ccode{&scan}), solver and harmonic settings
(\Ccode{&run}), and each plasma species (\Ccode{&spec_1}, \Ccode{&spec_2}, \ldots).
Tabulated or spacecraft-measured gyrotropic VDFs are supplied via a NumPy
\Ccode{.npz} file (\Ccode{vpar}, \Ccode{vperp}, \Ccode{f}, \Ccode{dvpar},
\Ccode{dvperp}); at load time, IVP automatically checks array nonnegativity,
weight normalization (Eq.~\eqref{eq:weights}), and background charge and current
neutrality.

From a Linux or WSL terminal, a simulation is launched with
\begin{verbatim}
./bo-ivp CASE.in --out OUTPUT --threads 8
\end{verbatim}
with \Ccode{./bo-ivp init} and \Ccode{--check} available to generate template
inputs and validate parameters before running. Each run writes plain-text column
tables to \Ccode{OUTPUT}: \Ccode{dispersion.array} lists $(k,\theta,\omega_r,\gamma)$
for the primary branch, and \Ccode{dispersion_modes.array} records all retained
coexisting modes, raw and step-corrected rates, and Maxwell residuals. Field and
moment time histories are saved in \Ccode{native/history.npz} (and as plain-text
tables when \Ccode{--fields} is added).

\subsection{Computational scaling and measured performance}\label{sec:performance}

Both the computing time per step and the memory footprint scale linearly with
$N_\mathrm{v}N_\phi$, where $N_\mathrm{v}=\sum_s n_{\parallel s}n_{\perp s}$ is
the total number of velocity-grid nodes and $N_\phi=2N+1$ is the number of
gyrophase harmonics. Table~\ref{tab:performance} summarizes single-step C++
kernel times and complete 1280-step runtimes on an Intel Core Ultra~9 285K
workstation (Ubuntu~24.04/WSL2, \Ccode{g++ 13.3}, Python~3.12). Parallel
propagation ($k_\perp=0$) runs faster per degree of freedom than oblique
propagation because decoupled harmonics replace cyclic tridiagonal solves with
simple divisions, and a complete 1280-step oblique whistler run on the light
grid finishes in $\sim 2\text{ s}$ on eight threads using $<0.4\text{ GiB}$ of
memory.

At a single wavevector (\Ccode{--threads}), OpenMP speedup scales well up to
about eight threads ($3.0\times$ on four threads for the $60^\circ$ kernel)
before tapering off due to CPU memory-bandwidth limits, though heavy
high-harmonic runs (such as Case~7 with $N=40$) still gain a $\sim 1.35\times$
speedup from 8 to 20 threads. Across multiple wavenumbers, independent growth
runs can also be executed concurrently in separate worker processes
(\Ccode{--jobs}), whereas damped and automatic scans step sequentially so each
point inherits pulse settings from its neighbor.

\begin{table*}[!tp]
\centering\small
\setlength{\tabcolsep}{4pt}
\caption{Measured computational performance of IVP on an Intel Core Ultra~9 285K
(\Ccode{g++ 13.3}, Ubuntu~24.04/WSL2). Top rows report C++ SDIRK2 step times for
two kinetic species; bottom rows report complete 1280-step runtimes (setup, time
stepping, Hankel-DMD, and output) and peak memory (RSS) on eight OpenMP threads
for the $50^\circ$ oblique whistler test ($N=8$, $N_\phi=17$).}\label{tab:performance}
\begin{tabular*}{\textwidth}{@{\extracolsep{\fill}}llrrcc@{}}
\toprule
Benchmark & Grid ($n_\parallel\times n_\perp$) & $N$ & Thr. & Time & Peak RSS (GiB)\\
\midrule
\multicolumn{4}{@{}l}{\textit{C++ SDIRK2 kernel step time (two kinetic species):}} & (ms/step) & \\
Parallel ($0^\circ$) & $64\times 24$ (each) & 4 & 1 & $6.43$ & ---\\
Parallel ($0^\circ$) & $64\times 24$ (each) & 4 & 4 & $1.39$ & ---\\
Oblique ($60^\circ$) & $96\times 32$ (each) & 8 & 1 & $32.29$ & ---\\
Oblique ($60^\circ$) & $96\times 32$ (each) & 8 & 4 & $10.66$ & ---\\
\midrule
\multicolumn{4}{@{}l}{\textit{Full 1280-step workflow ($50^\circ$ whistler, growth / damping):}} & (s) & \\
Light grid & e: $128\times 12$; p: $32\times 6$ & 8 & 8 & $1.9$ / $2.0$ & $0.37$ / $0.37$\\
Medium grid & e: $512\times 24$; p: $128\times 12$ & 8 & 8 & $21.9$ / $22.5$ & $0.48$ / $0.49$\\
Dense grid & e: $1024\times 48$; p: $256\times 24$ & 8 & 8 & $87.0$ / $95.4$ & $1.60$ / $1.74$\\
\bottomrule
\end{tabular*}
\end{table*}


\section{Benchmark tests}\label{sec:benchmarks}

To assess the accuracy and applicability of BO-IVP, we consider seven representative benchmark cases, with their physical and numerical parameters summarized in Table~\ref{tab:benchmarks}. 

The first benchmark uses oblique whistler waves at a fixed wavevector to illustrate the workflow and velocity-grid convergence. The second considers electrostatic Langmuir waves to test longitudinal mode excitation and SDIRK2 time-step correction. 

For the remaining benchmarks, we examine electromagnetic wave dispersion relations under various propagation conditions and for different VDFs, including bi-Maxwellian, non-Maxwellian, and spacecraft-measured distributions. The results are compared with BO \cite{Xie2019BO} for analytical VDFs, ALPS \cite{Verscharen2018ALPS} for tabulated VDFs, and BO-HH \cite{Xie2025BOArbitrary} for fitted VDFs where applicable; throughout this section, absolute differences against a reference solver are denoted by $|\Delta q|\equiv |q_{\text{BO-IVP}}-q_\mathrm{ref}|$ and relative percentage errors by $\epsilon_q\equiv 100\,|\Delta q|/|q_\mathrm{ref}|$ for $q\in\{\omega_r,\gamma\}$ (written $|\Delta\omega_r|,|\Delta\gamma|$ and $\epsilon_\omega,\epsilon_\gamma$).

\begin{table*}[!tp]
\centering\footnotesize
\setlength{\tabcolsep}{4.5pt}
\renewcommand{\arraystretch}{1.12}
\caption{Complete physical and numerical parameters for the seven representative
benchmarks (all species evolved kinetically). Reference units are electron (e)
or proton (p); $A_s\equiv T_{\perp s}/T_{\parallel s}$ (isotropic species have
$A_s=1$ and zero drift unless listed); velocity grids are
$n_{\parallel s}\times n_{\perp s}$; time step $h$ and duration $T$ are in
$\Omega_\mathrm{ref}^{-1}$. For tabulated equilibria (Cases~6a, 6b, and~7),
listed $\beta_{\parallel s}$, $A_s$, and drifts are moments of the input
tables. The rightmost column reports representative single-$k$ end-to-end wall
times measured on eight OpenMP threads on the workstation of
Table~\ref{tab:performance} (ranges reflect light--dense grids in Case~1,
growth / damping in Case~2, and the listed $h$ or $N$ ranges in Cases~3b and~7).}\label{tab:benchmarks}
\makeatletter
\def\pbox@hook{\raggedright}
\makeatother
\begin{tabular*}{\textwidth}{@{\extracolsep{\fill}}p{0.146\textwidth}p{0.361\textwidth}p{0.170\textwidth}ccr@{}}
\toprule
Case (unit, $\theta$) & Equilibrium parameters ($m_p/m_e$, $C^2$, $\beta_{\parallel s}$, $A_s$, $\eta_s$, $U_s$) & Grids ($n_\parallel\times n_\perp$) & $N$ & $(h,\,T)$ & Time (s)\\
\midrule
1. Oblique whistler (e, $50^\circ$) & $m_p/m_e=1836.15$, $C^2=544.62$; bi-Max.\ e ($\beta_{\parallel e}=0.5$, $A_e=4$ / $2.5$), p ($\beta_p=0.5$) & e: $128\times 12$--$1024\times 48$; p: $32\times 6$--$256\times 24$ & 8 & $0.125,\,160$ & $1.9\text{--}95.4$\\
\addlinespace[1pt]
2. Two-stream Langmuir (e, $0^\circ$) & $m_p/m_e=1836$, $C^2=4$; e$_c$ ($\eta_c=0.9$, $\beta_{\parallel c}=3.6\times10^{-4}$, $U_c=-1/90$); e$_b$ ($\eta_b=0.1$, $\beta_{\parallel b}=4\times10^{-5}$, $U_b=0.1$); p ($\beta_p=4\times10^{-4}$) & e$_c$, e$_b$: $512\times 8$ each; p: $64\times 8$ & 1 & $0.04$, $120/144$ & $4.4$ / $6.1$\\
\addlinespace[1pt]
3a. Parallel whistler (e, $0^\circ$) & $m_p/m_e=1836.15$, $C^2=544.62$; bi-Max.\ e ($\beta_{\parallel e}=0.5$, $A_e=2.5$), p ($\beta_p=0.5$) & e: $300\times 150$; p: $64\times 24$ & 1 & $0.04,\,160$ & $39.8$\\
\addlinespace[1pt]
3b. Parallel EMIC (p, $0^\circ$) & $m_p/m_e=1836.15$, $C^2=10^6$; bi-Max.\ p ($\beta_{\parallel p}=0.5$, $A_p=2.5$), e ($\beta_e=0.1$) & e: $128\times 24$; p: $200\times 100$ & 1 & $0.04$--$0.4,\,160$ & $2.0\text{--}16.7$\\
\addlinespace[1pt]
4. Three-species EMIC (p, $0^\circ$) & $m_p/m_e=1836.15$, $C^2=10^6$; $\eta_{p,\alpha,e}=1,0.05,1.1$; $Z_\alpha=2$, $\mu_\alpha=4$; p ($\beta_{\parallel p}=0.5$, $A_p=2.5$), $\alpha$ ($\beta_\alpha=0.05$), e ($\beta_e=0.1$) & e: $256\times 24$; p, $\alpha$: $200\times 100$ each & 1 & $0.4,\,160$ & $4.3$\\
\addlinespace[1pt]
5. Oblique whistler (e, $80^\circ$) & $m_p/m_e=1836.15$, $C^2=544.62$; bi-Max.\ e ($\beta_{\parallel e}=0.5$, $A_e=2.5$), p ($\beta_p=0.5$) & e: $200\times 100$; p: $64\times 24$ & 12 & $0.04,\,640$ & $517$\\
\addlinespace[1pt]
6a. $\kappa=4$ firehose (p, $45^\circ$) & $m_p/m_e=1836.0$, $C^2=10^6$; tab.\ $\kappa=4$ p ($\beta_{\parallel p}=4.23$, $A_p=0.50$); Max.\ e ($\beta_e=1.0$) & e: $3072\times 48$; p: $401\times 201$ & 8 & $0.08,\,160$ & $486$\\
\addlinespace[1pt]
6b. MMS1 Event~1 (p, $0^\circ$) & $m_p/m_e=1835.87$, $C^2=4.91\times 10^6$; obs.\ MMS1 p ($\beta_{\parallel p}=0.871$, $A_p=1.573$, $U_p=-2.97\times 10^{-3}$); Max.\ e ($\beta_e=0.523$, $U_e=U_p$) & e: $128\times 24$; p: $178\times 122$ & 1 & $0.4,\,160$ & $2.8$\\
\addlinespace[1pt]
7. Ion shell H2--H6 (p, $89^\circ$) & $m_p/m_e=100$, $C^2=225$; tab.\ shell p ($\eta_s=0.1$, $v_s\approx 2.0$, $\beta_{\parallel s}=\beta_{\perp s}=0.298$); core p ($\eta_c=0.9$, $\beta_c=1.68\times 10^{-3}$); e ($\beta_e=1.87\times 10^{-3}$) & shell p: $251\times 126$; core p, e: $64\times 24$ each & 20--40 & $0.04,\,348$ & $713\text{--}1373$\\
\bottomrule
\end{tabular*}
\end{table*}

\subsection{A workflow example and grid convergence}
\label{sec:bench_whistler50}

To illustrate the workflow of BO-IVP and examine its velocity-grid convergence, we consider oblique whistler waves at $kd_e=0.7$ and $\theta=50^\circ$ in a bi-Maxwellian plasma (Case~1 in Table~\ref{tab:benchmarks}). We examine both growing ($A_e=4$) and damped ($A_e=2.5$) modes.

\begin{figure}[!htbp]
\centering
\includegraphics[width=3.36in]{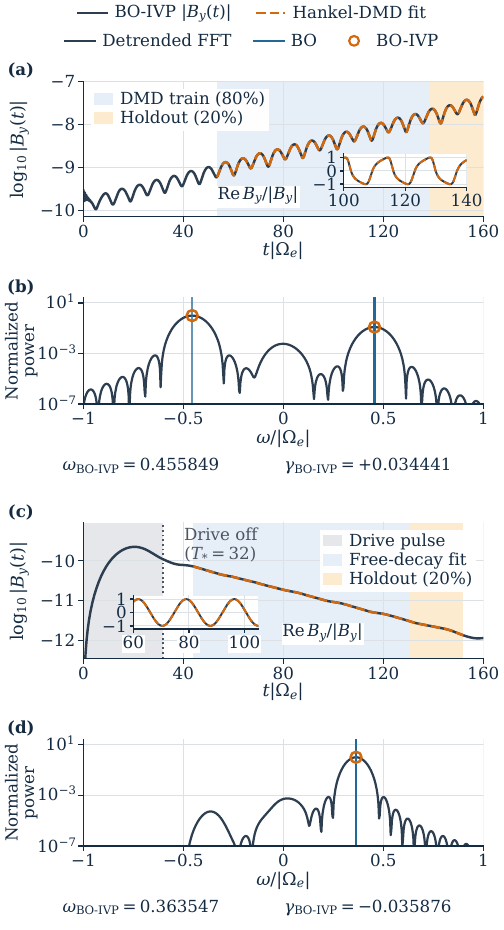}
\caption{Time evolution, Hankel-DMD reconstruction, and detrended frequency spectra of oblique whistler waves at $kd_e=0.7$ and $\theta=50^\circ$ (\Ccode{e: 1024x48, p: 256x24}, $N=8$, $h=0.125$, $T=160$).
(a) Growing modes ($A_e=4$): $\log_{10}|B_y(t)|$ and Hankel-DMD reconstruction ($80\%$ training and $20\%$ prediction). The inset shows the normalized oscillation $\operatorname{Re}B_y/|B_y|$.
(b) Detrended frequency spectrum of the complex mode amplitude $B_y(t)e^{-\gamma t}$, showing two peaks at $\pm\omega_\mathrm{BO}$ (whose unequal heights reflect the random initial projections onto the forward and backward modes).
(c) Damped mode ($A_e=2.5$): magnetic field evolution driven by a right-hand-polarized transverse current pulse ($0\le t|\Omega_e|\le 32$, shaded region), followed by free decay and Hankel-DMD reconstruction.
(d) Detrended frequency spectrum during free decay, showing a single peak consistent with $\omega_\mathrm{BO}$.}
\label{fig:single_k}
\end{figure}

Figure~\ref{fig:single_k} shows the magnetic-field evolution and frequency spectra for the growing and damped cases using the dense velocity grid. In both cases, we fit the wave signal with Hankel-DMD in the first $80\%$ of the time window (blue region) and test the fitted curve against the simulation in the last $20\%$ (orange region).

In the growth run (Fig.~\ref{fig:single_k}a), the random initial perturbation excites both forward ($\omega_r>0$) and backward ($\omega_r<0$) whistler waves. Because both waves grow at the same rate $\gamma$, $|B_y(t)|$ increases exponentially while showing a periodic beating pattern. In the last $20\%$ test region, the relative difference between the Hankel-DMD curve and the simulated $B_y(t)$ is about $10^{-9}$. The corresponding frequency spectrum (Fig.~\ref{fig:single_k}b) shows two peaks at $\pm\omega_\mathrm{BO}$, consistent with BO-PDRK. The two peaks have different heights because the random initial perturbation gives the forward and backward waves different starting amplitudes.

In the damping run (Fig.~\ref{fig:single_k}c), we apply a right-hand-polarized transverse current pulse ($T_*=32\,|\Omega_e|^{-1}$) to excite the positive-frequency branch ($\omega_r>0$). The forward whistler dominates the free-decay spectrum. After the pulse ends, $|B_y(t)|$ decays by two orders of magnitude, and in the last $20\%$ test region the relative difference between the Hankel-DMD curve and the simulated $B_y(t)$ is about $10^{-5}$. The corresponding frequency spectrum (Fig.~\ref{fig:single_k}d) shows a single peak at $\omega_\mathrm{BO}$, consistent with BO-PDRK.

Table~\ref{tab:whistler50} summarizes $\epsilon_\omega$, $\epsilon_\gamma$, and the Amp\`ere residuals $r_A$ against converged BO solutions across the three velocity grids of Table~\ref{tab:performance}. Refining from the medium to the dense grid changes both $\omega_{\text{BO-IVP}}$ and $\gamma_{\text{BO-IVP}}$ by less than $10^{-5}\%$, demonstrating velocity-grid convergence. The Amp\`ere residuals remain below $10^{-9}$ for all three grids. Even with the light grid (\Ccode{e: 128x12, p: 32x6}), both $\epsilon_\omega$ and $\epsilon_\gamma$ remain within $1.5\times 10^{-4}\%$, with a runtime of approximately $2\text{ s}$ per run. 
The small differences between BO-IVP and BO may arise from harmonic truncation, finite velocity-domain truncation, and Pad\'e approximation errors.

\begin{table*}[!tp]
\centering\small
\setlength{\tabcolsep}{6pt}
\caption{Grid convergence and verification against converged BO solutions ($N_\mathrm{BO}=96$, $J=24$ Pad\'e poles) for the $50^\circ$ oblique whistler benchmark at $kd_e=0.7$ ($N=8$, $h=0.125$, $T=160$, electron cyclotron units), where $(\omega_\mathrm{BO},\gamma_\mathrm{BO})\approx(0.456,\,+0.0344)$ for growth ($A_e=4$) and $(0.364,\,-0.0359)$ for damping ($A_e=2.5$). Relative percentage errors are $\epsilon_q=100\,|q_{\text{BO-IVP}}-q_\mathrm{BO}|/|q_\mathrm{BO}|$ ($q\in\{\omega_r,\gamma\}$).}\label{tab:whistler50}
\begin{tabular*}{\textwidth}{@{\extracolsep{\fill}}llcccr@{}}
\toprule
Level & Grid ($n_\parallel\times n_\perp$, e / p) & $\epsilon_\omega$ (\%) & $\epsilon_\gamma$ (\%) & $r_A$ & Time (s)\\
\midrule
\multicolumn{6}{@{}l}{\textit{Growth ($A_e=4$):}}\\
Light & $128\times 12$ / $32\times 6$ & $1.5\times 10^{-5}$ & $1.9\times 10^{-5}$ & $5.5\times 10^{-11}$ & 1.9\\
Medium & $512\times 24$ / $128\times 12$ & $1.5\times 10^{-5}$ & $2.3\times 10^{-5}$ & $5.1\times 10^{-12}$ & 21.9\\
Dense & $1024\times 48$ / $256\times 24$ & $1.5\times 10^{-5}$ & $2.3\times 10^{-5}$ & $1.6\times 10^{-11}$ & 87.0\\
\midrule
\multicolumn{6}{@{}l}{\textit{Damping ($A_e=2.5$):}}\\
Light & $128\times 12$ / $32\times 6$ & $5.9\times 10^{-5}$ & $1.5\times 10^{-4}$ & $4.9\times 10^{-10}$ & 2.0\\
Medium & $512\times 24$ / $128\times 12$ & $6.0\times 10^{-5}$ & $1.4\times 10^{-4}$ & $6.4\times 10^{-10}$ & 22.5\\
Dense & $1024\times 48$ / $256\times 24$ & $6.0\times 10^{-5}$ & $1.4\times 10^{-4}$ & $6.8\times 10^{-10}$ & 95.4\\
\bottomrule
\end{tabular*}
\end{table*}

\subsection{Electrostatic wave benchmarks}
\label{sec:bench_langmuir}

To test BO-IVP on electrostatic modes and verify the SDIRK2 time-step correction, we consider parallel Langmuir waves ($\theta=0^\circ$, $N=1$) in a two-electron-beam plasma (Case~2 in Table~\ref{tab:benchmarks}), where longitudinal modes decouple from transverse electromagnetic waves. We scan 17 wavenumbers over $k_\parallel d_e=10\text{--}50$, using a longitudinal initial perturbation for growing modes ($k_\parallel d_e\le 37.5$) and an external longitudinal electric-field pulse for damped modes ($k_\parallel d_e\ge 40$).

\begin{figure}[!htbp]
\centering
\includegraphics[width=3.36in]{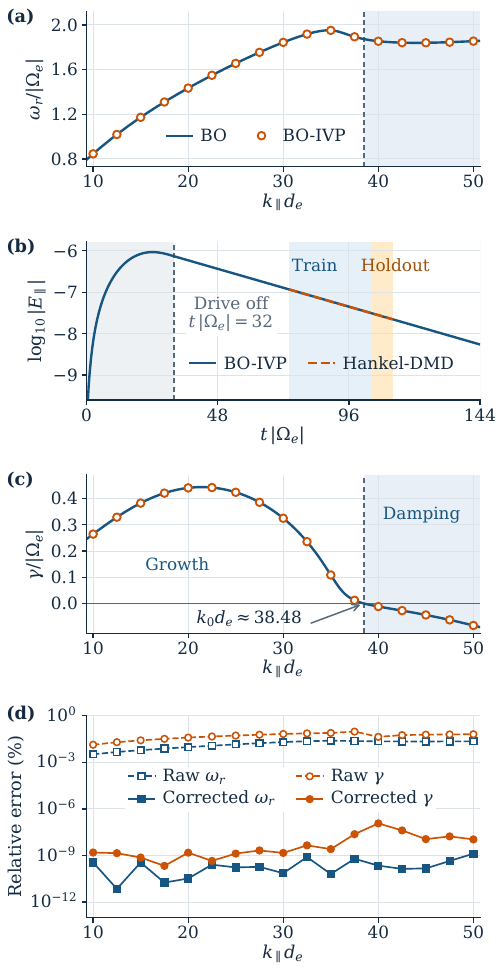}
\caption{Dispersion relations and numerical tests for electrostatic two-stream Langmuir waves ($\theta=0^\circ$, $C=2$, $N=1$, $h|\Omega_e|=0.04$), compared with BO ($N=1$, $J=24$).
(a, c) Real frequency $\omega_r/|\Omega_e|$ and growth/damping rate $\gamma/|\Omega_e|$ across beam-driven growth ($k_\parallel d_e=10\text{--}37.5$) and Landau damping ($k_\parallel d_e=40\text{--}50$), with marginal stability at $k_0d_e\approx 38.48$.
(b) Longitudinal electric-field evolution $\log_{10}|E_\parallel(t)|$ and Hankel-DMD fit at $k_\parallel d_e=45$ (driven over $0\le t|\Omega_e|\le 32$, followed by free decay).
(d) Relative percentage errors $\epsilon_\omega$ and $\epsilon_\gamma$ against BO before (``Raw'') and after (``Corrected'') the SDIRK2 time-step correction \eqref{eq:R_main}.}
\label{fig:langmuir}
\end{figure}

Figures~\ref{fig:langmuir}a and \ref{fig:langmuir}c compare the dispersion relations obtained from BO-IVP and BO-PDRK. The Langmuir branch extends from beam-driven growth ($\gamma_\mathrm{max}\approx 0.44\,|\Omega_e|$) through marginal stability ($k_0d_e\approx 38.48$) to Landau damping. Across all 17 wavenumbers, $\epsilon_\omega$ and $\epsilon_\gamma$ against BO-PDRK remain below $10^{-6}\%$, with Amp\`ere and free-decay Gauss residuals below $10^{-12}$ and $10^{-9}$, respectively.

Figure~\ref{fig:langmuir}b shows the damped response at $k_\parallel d_e=45$: after the pulse ends at $t|\Omega_e|=32$, $|E_\parallel(t)|$ decays exponentially, and in the last $20\%$ test region the relative difference between the Hankel-DMD curve and the simulated $E_\parallel(t)$ is about $10^{-9}$. Figure~\ref{fig:langmuir}d compares $\epsilon_\omega$ and $\epsilon_\gamma$ against BO-PDRK before (``Raw'') and after (``Corrected'') the SDIRK2 time-step correction \eqref{eq:R_main}, showing that the correction reduces $\epsilon_\omega$ and $\epsilon_\gamma$ from $10^{-3}\text{--}10^{-1}\%$ down to $10^{-11}\text{--}10^{-7}\%$ across both growing and damped modes.

\subsection{Electromagnetic wave benchmarks}
\label{sec:bench_em_sweeps}

Here, we evaluate BO-IVP using five electromagnetic wave benchmarks of increasing physical and numerical complexity (Table~\ref{tab:benchmarks}). The corresponding dispersion relations are shown in Figures~\ref{fig:parallel}--\ref{fig:shell}.

\subsubsection{Case 3a and Case 3b}
\begin{figure}[!htbp]
\centering
\includegraphics[width=3.36in]{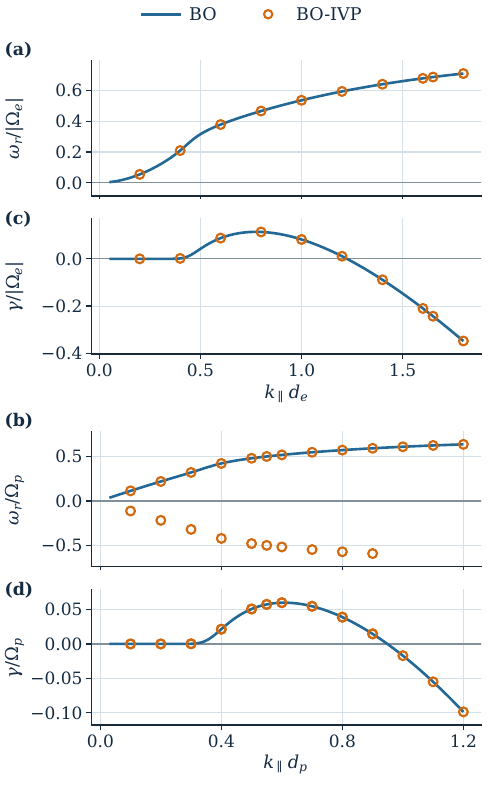}
\caption{Comparison of dispersion relations obtained from BO-IVP and BO for parallel waves in bi-Maxwellian plasmas:
(a, c) parallel whistler waves in electron units and (b, d) parallel ion-cyclotron waves in proton units. BO-IVP accurately reproduces both growing and damped modes and captures ion-cyclotron modes with both positive and negative $\omega_r$.}
\label{fig:parallel}
\end{figure}

Figure~\ref{fig:parallel} compares the dispersion relations of parallel whistler and ion-cyclotron waves in bi-Maxwellian plasmas ($\theta=0^\circ$, $N=1$; Cases~3a and~3b) obtained from BO-IVP and BO. For both modes, BO-IVP and BO predict weak growth at low wavenumbers, a peak in the growth rate, and strong cyclotron damping at higher wavenumbers.
For whistler waves, $|\Delta\omega_r|$ and $|\Delta\gamma|$ are of order $10^{-6}\,|\Omega_e|$ or smaller at the nine sampled wavenumbers up to $k_\parallel d_e=1.65$. At $k_\parallel d_e=1.8$, where the wave is strongly damped, both differences are of order $10^{-4}\,|\Omega_e|$, but $\epsilon_\omega$ and $\epsilon_\gamma$ remain below $0.1\%$. For ion-cyclotron waves, $|\Delta\omega_r|$ and $|\Delta\gamma|$ remain within $10^{-6}\,\Omega_p$ across all tested wavenumbers.

\subsubsection{Case 4 and Case 5}
\begin{figure}[!htbp]
\centering
\includegraphics[width=3.36in]{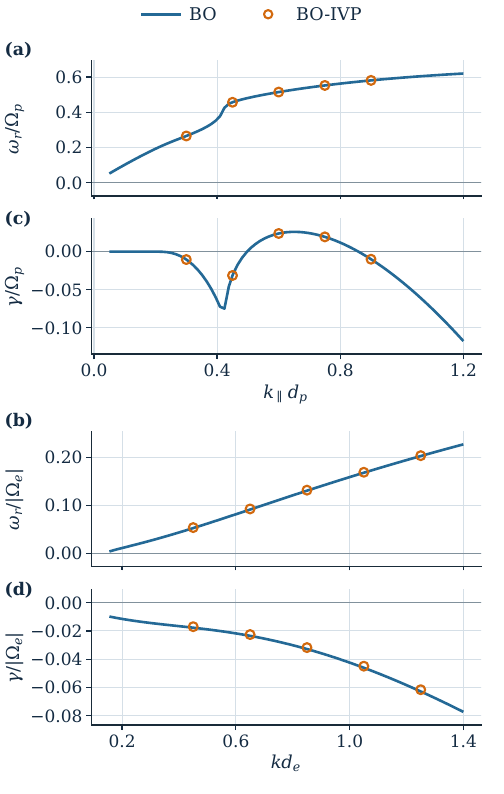}
\caption{Comparison of dispersion relations obtained from BO-IVP and BO-PDRK:
(a, c) parallel ion-cyclotron waves in a three-species (e/p/$\alpha$) plasma and (b, d) highly-oblique whistler waves ($\theta=80^\circ$, $N=12$).}
\label{fig:multi_oblique}
\end{figure}

Figure~\ref{fig:multi_oblique} compares the dispersion relations obtained from BO-IVP and BO for ion-cyclotron waves in a three-species plasma (Case~4) and highly-oblique whistler waves in a bi-Maxwellian plasma (Case~5).

For ion-cyclotron waves (Fig.~\ref{fig:multi_oblique}a, c), the presence of alpha particles introduces a heavy-ion cyclotron damping dip near $k_\parallel d_p\approx 0.42$, separating low-$k_\parallel$ damping from higher-$k_\parallel$ growth. Across the scanned branch, the relative errors $\epsilon_\omega$ and $\epsilon_\gamma$ with respect to BO are below $10^{-2}\%$, and $|\Delta\omega_r|,|\Delta\gamma|\lesssim 10^{-6}\,\Omega_p$.

For highly-oblique whistler waves (Fig.~\ref{fig:multi_oblique}b, d), the large wave normal angle ($\theta=80^\circ$) leads to strong coupling between gyrophase harmonics ($N=12$, $N_\phi=25$). On the damped whistler branch, the differences $|\Delta\omega_r|$ and $|\Delta\gamma|$ between BO-IVP and BO-PDRK are of order $10^{-3}\,|\Omega_e|$ and may arise from the finite velocity domain ($|v_\parallel|\le 4w_{\parallel s}$ and $v_\perp\le 4w_{\perp s}$).

\subsubsection{Case 6a and Case 6b}

\begin{figure}[!htbp]
\centering
\includegraphics[width=3.36in]{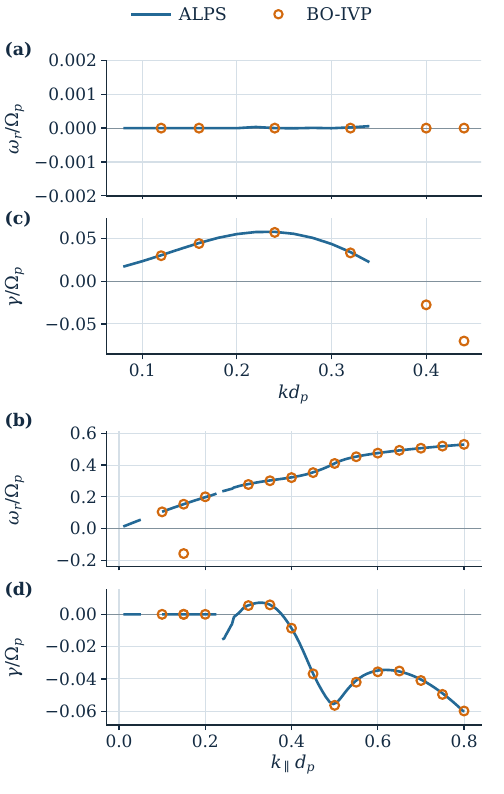}
\caption{Comparison of dispersion relations obtained from BO-IVP and ALPS using tabulated VDFs:
(a, c) oblique nonpropagating firehose modes ($\theta=45^\circ$, $\omega_r=0$) for a proton $\kappa$ distribution with $\kappa=4$, covering both growing and damped modes;
(b, d) parallel ion-cyclotron waves for a proton VDF measured by MMS1 (Event~1 of [\onlinecite{Zhao2020MMS}]), where BO-IVP captures the non-monotonic variation of the damping rate and identifies modes with both positive and negative $\omega_r$ at $k_\parallel d_p=0.15$.}
\label{fig:tabulated}
\end{figure}

Figure~\ref{fig:tabulated} compares the dispersion relations obtained from BO-IVP and ALPS \cite{Verscharen2018ALPS} for a tabulated $\kappa$ distribution (Case~6a) and a spacecraft-measured proton VDF (Case~6b). In both cases, BO-IVP uses the tabulated VDFs directly, without fitting or velocity-space differentiation.

For the oblique firehose instability at $\theta=45^\circ$ and $N=8$ (Fig.~\ref{fig:tabulated}a, c), we consider a proton $\kappa$ distribution with $\kappa=4$.\cite{Summers1991Kappa} BO-IVP reproduces the nonpropagating mode ($\omega_r=0$), with $\epsilon_\gamma\approx 1\text{--}3\%$ and $|\Delta\gamma|<10^{-3}\,\Omega_p$ over $kd_p=0.12\text{--}0.32$. Beyond $kd_p=0.34$, where the ALPS results terminate, BO-IVP further identifies damped modes at $kd_p=0.40$ and $0.44$. Both modes satisfy all internal validation criteria, with Amp\`ere residuals of $r_A\approx 4\times 10^{-4}$ and consistent growth/damping rates and polarizations across multiple time windows.

For ion-cyclotron waves (Fig.~\ref{fig:tabulated}b, d), we use a proton VDF measured by MMS1 in the magnetosheath on 2018 October 7 (Event~1 of [\onlinecite{Zhao2020MMS}]), represented on a $178\times 122$ velocity grid. For parallel propagation, BO-IVP closely reproduces the dispersion relation obtained from ALPS over $k_\parallel d_p=0.10\text{--}0.80$, including the weak growth ($\gamma_\mathrm{max}\approx 7\times 10^{-3}\,\Omega_p$) and the non-monotonic variation of the damping rate. At $k_\parallel d_p=0.25$, near marginal stability, the extracted mode is rejected because it does not satisfy the validation criteria. Across the 15 accepted wavenumbers, the median relative errors against ALPS are $\epsilon_\omega\approx 0.2\%$ and $\epsilon_\gamma\approx 1.5\%$.

\subsubsection{Case 7}

\begin{figure}[!htbp]
\centering
\includegraphics[width=3.36in]{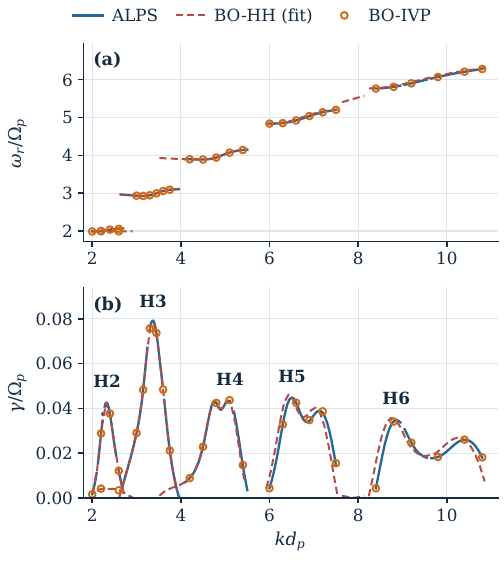}
\caption{Comparison of dispersion relations for quasi-perpendicular ion-shell-driven Bernstein waves ($\theta\approx 89^\circ$) across harmonic bands H2--H6 ($N=20\text{--}40$): (a) real frequency and (b) growth rate. The BO-IVP results (orange circles) are compared with those obtained from ALPS (solid blue curves) and BO-HH using a fitted VDF (dashed red curves). \mbox{BO-IVP} captures all five unstable harmonic bands, including two coexisting modes in H2.}
\label{fig:shell}
\end{figure}

Figure~\ref{fig:shell} compares the dispersion relations of quasi-perpendicular ion-Bernstein waves ($\theta\approx 89^\circ$) obtained from BO-IVP, ALPS, and BO-HH \cite{Xie2025BOArbitrary} for a three-species plasma containing a tabulated ion shell distribution (Case~7). The shell distribution is represented on a $251\times 126$ velocity grid. Resolving the five unstable harmonic bands (H2--H6) over $kd_p\approx 2\text{--}11$ requires high gyrophase harmonic orders ($N=20\text{--}28$ for H2--H5 and $N=40$ for H6).

BO-IVP resolves all five harmonic bands, including two coexisting modes in H2. Against ALPS, both $|\Delta\omega_r|$ and $|\Delta\gamma|$ remain below $10^{-3}\,\Omega_p$, with a median $\epsilon_\gamma$ below $0.5\%$. The BO-IVP results for the tabulated shell distribution also agree with those obtained from BO-HH using a fitted VDF.


\section{Discussion}\label{sec:discussion}

\subsection{Numerical accuracy and mode reliability}

The numerical accuracy of IVP depends on four factors: (i) velocity-space bounds and grid resolution, which determine the accuracy of equilibrium moments and phase mixing; (ii) the gyrophase harmonic order $N$, which should be sufficiently large relative to the coupling scale $k_\perp v_\perp/|\Omega_s|$ for oblique waves; (iii) the SDIRK2 time step $h$, whose effect on the extracted rates can be corrected by analytic rate inversion for well-resolved modes ($|h\lambda|\le 0.5$); and (iv) the simulation duration $T$ and Hankel-DMD fitting windows. The effects of these factors should be examined independently.

\begin{figure}[!htbp]
\centering
\includegraphics[width=3.36in]{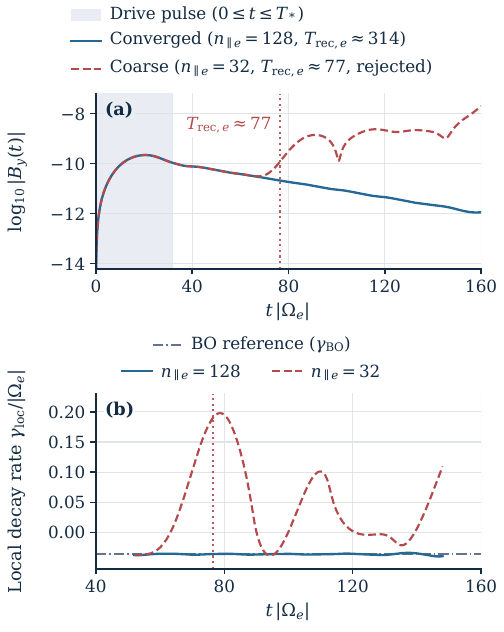}
\caption{Illustration of parallel velocity-grid recurrence for damped oblique whistler waves ($\theta=50^\circ$, $kd_e=0.7$, $A_e=2.5$, $T=160|\Omega_e|^{-1}$).
(a) Free-decay magnetic field amplitude $\log_{10}|B_y(t)|$ obtained using the converged light grid ($n_{\parallel e}=128$, $T_{\mathrm{rec},e}\approx 314$) and a coarse grid ($n_{\parallel e}=32$, $T_{\mathrm{rec},e}\approx 77$, vertical dotted line). The coarse-grid result exhibits artificial recurrence near $T_{\mathrm{rec},e}$ and is automatically rejected by IVP.
(b) Local damping rate $\gamma_\mathrm{loc}(t)$ estimated using sliding time windows. The damping rate obtained with the converged grid remains consistent with $\gamma_\mathrm{BO}$, whereas that obtained with the coarse grid exhibits large oscillations.}
\label{fig:recurrence}
\end{figure}

For a uniform parallel velocity grid with spacing $\Delta v_\parallel$, free-streaming phase mixing leads to numerical recurrence on a timescale $T_\mathrm{rec}\simeq 2\pi/(|k_\parallel|\Delta v_\parallel)$.\cite{Cheng1976Vlasov} Although a longer simulation improves the frequency resolution of closely spaced modes, numerical recurrence can contaminate the results when $T>T_\mathrm{rec}$. Figure~\ref{fig:recurrence} illustrates this effect for the $50^\circ$ damped whistler waves. Reducing $n_{\parallel e}$ from 128 ($T_{\mathrm{rec},e}\approx 314\,|\Omega_e|^{-1}>T$) to 32 ($T_{\mathrm{rec},e}\approx 77\,|\Omega_e|^{-1}<T$) has little effect on the early free decay but produces an artificial rebound near $t=T_{\mathrm{rec},e}$, leading to large variations in the extracted damping rate. IVP automatically rejects this run through its multi-window repeatability checks. In practice, maintaining $T<T_\mathrm{rec}$ and checking repeatability across multiple windows help avoid recurrence errors.

The different particle dynamics parallel and perpendicular to $\vect B_0$ explain why the benchmarks in Table~\ref{tab:benchmarks} generally use $n_\parallel\gg n_\perp$. In the parallel direction, free-streaming phase mixing and sharp wave--particle resonances require fine velocity resolution. In the perpendicular direction, particles undergo bounded gyromotion without free-streaming recurrence, and $v_\perp$ enters the response through Bessel-weighted integrals (or low-order moments for $k_\perp=0$). For smooth VDFs, Gauss--Legendre quadrature with $n_\perp=8\text{--}48$ generally provides sufficient accuracy in the present benchmarks. Higher perpendicular resolution may be required for strong harmonic coupling or VDFs with sharp perpendicular structures, such as the ion shell distribution in Case~7.

The damped modes extracted from finite-time free decay require careful interpretation. An exponentially damped signal may represent a transient Landau-damped collective response rather than an isolated eigenmode of the finite-grid system. Its correspondence to a root of the analytically continued Vlasov dispersion relation is therefore not guaranteed. When multiple damped modes coexist, the least-damped excited mode generally dominates the late-time evolution. Extracting a specific damped mode may require an appropriate driving frequency and polarization or branch continuation from a nearby unstable mode. Similarly, a coexisting unstable mode, if excited, can mask damped modes at late times unless they belong to decoupled polarization sectors, as in strictly parallel propagation. The reliability of the extracted damped modes is assessed through velocity-grid convergence, multi-window repeatability, Maxwell and continuity checks \eqref{eq:observed_maxwell}, and comparisons with reference dispersion solvers where available.

\subsection{Comparison with frequency-domain solvers}

Existing frequency-domain solvers employ different numerical approaches to determine plasma wave dispersion relations. For example, BO-PDRK uses rational $J$-pole approximations to the plasma dispersion function $\mathcal{Z}(\zeta)$, while BO-HH additionally employs orthogonal-basis expansions to represent arbitrary VDFs. ALPS requires numerical velocity-space derivatives and VDF fitting for the analytic continuation of damped modes. Its iterative root-finding procedure requires initial root guesses and may switch between closely spaced dispersion branches.

IVP instead directly evolves the linearized Vlasov--Maxwell system without VDF fitting, explicit velocity-space derivatives of the background VDFs, or initial root guesses. Its accuracy depends primarily on numerical discretization and mode extraction. Moreover, IVP can identify multiple coexisting modes from a single run and provides the temporal evolution of electromagnetic fields and plasma moments. While matrix-eigenvalue solvers are generally more efficient for full-spectrum calculations with analytical bi-Maxwellian VDFs, IVP provides a complementary approach, particularly for complex non-Maxwellian and spacecraft-measured VDFs.

\subsection{Computational limitations and future extensions}

The main practical limitation of the current version of IVP is its slow runtime for waves at large propagation angles and high-order cyclotron harmonics (such as Cases~5, 6a, and~7 in Table~\ref{tab:benchmarks}). Because the time-stepping cost scales as $O(N_\mathrm{v}N_\phi N_\mathrm{steps})$, three factors combine to slow down these runs. First, strong finite-gyroradius coupling (large $k_\perp v_\perp/|\Omega_s|$) requires a large harmonic cutoff $N$ to reach convergence ($N=8\text{--}40$ in our tests, or $N_\phi=2N+1$ up to $81$). Second, oblique and high-harmonic modes often require finer perpendicular velocity grids ($n_\perp$) and more time steps ($N_\mathrm{steps}$). Third, each implicit stage must solve coupled cyclic tridiagonal systems instead of simple parallel-propagation divisions, and multi-core speedup on CPUs is limited by memory read/write bandwidth (Section~\ref{sec:performance}). As a result, while a parallel-propagation point typically finishes in a few seconds, a single wavevector in Cases~5, 6a, and~7 takes roughly $8\text{--}23\text{ min}$ on eight CPU threads (Table~\ref{tab:benchmarks}), making dense multi-wavenumber scans time-consuming.

We plan to overcome this bottleneck along two directions. First, we have already identified an improved numerical method that substantially accelerates oblique-propagation and high-harmonic calculations, and we will incorporate it in a future update of IVP. Second, the solver structure is well suited for GPU parallelization, because all velocity-grid nodes are updated independently within each stage and couple only through the total current sum and a $6\times 6$ field solve; a double-precision GPU backend that advances many velocity nodes and multiple wavevectors simultaneously is also planned.

Finally, the present solver is restricted to linear perturbations in nonrelativistic plasmas with homogeneous, gyrotropic equilibria. Future extensions will incorporate relativistic dynamics and nongyrotropic VDFs.

\section{Conclusion}\label{sec:conclusions}

In this work, we have developed IVP, a linear time-domain solver for plasma waves and kinetic instabilities in magnetized multi-species plasmas with arbitrary gyrotropic VDFs. By evolving linearized Lagrangian particle trajectories coupled to Maxwell's equations, IVP directly evaluates charge and current densities through weighted velocity-space integrals, without VDF fitting, velocity-space differentiation of background VDFs, or artificial collisions.

The numerical implementation of IVP incorporates three key techniques. First, implicit SDIRK2 time integration combined with analytic time-step correction enables stable time advancement and accurate determination of complex wave frequencies. Second, the Fourier representation of the gyrophase dependence and the Schur-complement solver reduce the coupled particle--field system to independent local particle solves and a fixed $6\times 6$ field system, yielding a computational cost of $O(N_\mathrm{v}N_\phi)$ per time step. Third, Gauss-consistent excitation and multi-channel Hankel-DMD, combined with numerical repeatability and physical consistency checks, enable the automatic extraction of wave frequencies, growth/damping rates, and polarizations without initial root guesses.

We have performed seven representative benchmarks covering electrostatic and electromagnetic waves at electron and ion scales, propagation angles ranging from parallel to quasi-perpendicular, and analytical, tabulated, and spacecraft-measured VDFs. The IVP results show good agreement with those obtained from ALPS and earlier solvers in the BO family. These benchmarks demonstrate the capability of IVP to identify both growing and damped modes, distinguish multiple coexisting modes, and resolve high-order cyclotron harmonics while preserving Gauss's law without field projection.

Finally, we note several limitations of IVP. Its accuracy and reliability depend on the velocity-grid resolution, harmonic order, time step, and the duration of the time series used for mode extraction. Growing or weakly damped modes may also mask strongly damped modes, and strongly oblique or high-harmonic runs remain slow in the present version because convergence requires large $N$. Despite these limitations, IVP complements existing dispersion solvers, particularly for VDFs that are difficult to represent analytically. Future updates will incorporate our faster oblique and high-harmonic solver, GPU acceleration, and extensions to relativistic dynamics and nongyrotropic VDFs.

\section*{Acknowledgments}
This work was supported by the National Natural Science Foundation of China
(Grant No.\ 42374196). The authors thank the NASA Magnetospheric Multiscale
(MMS) mission team for providing the spacecraft particle data used in the
magnetosheath benchmark, and the developers of the open-source ALPS code used
for reference comparisons.

During the preparation of this work, the authors used large language models
for programming assistance and manuscript language editing. After using
these tools, the authors reviewed, independently verified, and edited all code
and content as needed and take full responsibility for the content of the
published article.

\section*{Author Declarations}
\subsection*{Conflict of Interest}
The authors have no conflicts to disclose.

\subsection*{Author Contributions}
\noindent\textbf{Xudong Guo} extended the method to electromagnetic waves
propagating at arbitrary angles to the background magnetic field in plasmas
with gyrotropic equilibrium distributions (Methodology), implemented
the time integration algorithm and optimized the code (Software), compared
the benchmark results with reference solutions (Validation), and wrote
the manuscript (Writing -- original draft).

\noindent\textbf{Huasheng Xie} conceived the physical approach and formulated
the original method (Conceptualization, Methodology).

\noindent\textbf{Jinsong Zhao} supervised the research (Supervision), acquired
the funding (Funding acquisition), provided the research platform and computing
hardware used in this study (Resources), and reviewed and edited the manuscript
(Writing -- review \& editing).

\section*{Data Availability}
{\raggedright The BO-IVP software is available at \mbox{\url{https://github.com/FusionAlpha/boivp}}.\par
The MMS1 burst-mode ion distributions for the 7~October 2018 event in
Case~6b are available from the
\href{https://lasp.colorado.edu/mms/sdc/public/search/}{MMS Science Data Center}
(data product \mbox{\small\texttt{MMS1\_FPI\_BRST\_L2\_DIS-DIST}}).\cite{Gershman2022MMS1DIS}\par}

\appendix
\makeatletter
\renewcommand{\p@section}{\appendixname~}
\makeatother

\section{Normalization and velocity moments}\label{app:moments}

For $\alpha\in\{\parallel,\perp\}$, the ratio of particle to magnetic pressure is
$\beta_{\alpha s}=2\mu_0 n_{0s}T_{\alpha s}/B_0^2$, with temperature
$T_{\alpha s}$ in energy units and vacuum permeability $\mu_0$.
In the units of \eqref{eq:units}--\eqref{eq:species_units}, let
$\langle g\rangle_s=\int F_s g\,\dd^3v$ be the average of $g(\vect v)$ over
the normalized distribution $F_s$ and $U_s=\langle v_\parallel\rangle_s$ the parallel drift. Then
\begin{equation}
\beta_{\parallel s}=2\eta_s\mu_s\langle(v_\parallel-U_s)^2\rangle_s,\qquad
\beta_{\perp s}=\eta_s\mu_s\langle v_\perp^2\rangle_s .
\end{equation}
Here $v_\perp^2=v_x^2+v_y^2$ already includes two components.
A bi-Maxwellian with thermal speeds $w_{\parallel s}$ and $w_{\perp s}$ has
\begin{align}
F_s&=\frac{\exp[-(v_\parallel-U_s)^2/w_{\parallel s}^2-v_\perp^2/w_{\perp s}^2]}
{\pi^{3/2}w_{\parallel s}w_{\perp s}^2},\notag\\
w_{\parallel s}^2&=\frac{\beta_{\parallel s}}{\eta_s\mu_s},\qquad
w_{\perp s}^2=\frac{T_{\perp s}}{T_{\parallel s}}w_{\parallel s}^2 .
\label{eq:bimax}
\end{align}
For electrons ($e$) and protons ($p$) of equal density, the inertial lengths
$d_s$, cyclotron frequencies $\Omega_s$, and Alfv\'en speeds $v_{As}=|\Omega_s|d_s$ satisfy
\begin{equation}
\begin{gathered}
d_e=d_p\sqrt{m_e/m_p},\qquad
|\Omega_e|=(m_p/m_e)\Omega_p,\\
v_{Ae}=v_{Ap}\sqrt{m_p/m_e}.
\end{gathered}
\end{equation}

\section{The Vlasov equation and charge conservation}\label{app:consistency}

In \eqref{eq:pushforward}, the first term describes particles moving into
or out of a volume, and the second describes particles entering or leaving
a velocity range. The equilibrium $f_{0s}=\eta_sF_s$ is independent of
time and gyrophase. Thus the operator in \eqref{eq:linear_vlasov} gives
$\mathcal D_{0s}(f_{0s}c_s)=f_{0s}\mathcal D_{0s}c_s$ for the compression
$c_s=-\ii\vect k\cdot\vect\xi_s$. For smooth $f_{0s}$, \eqref{eq:xi}--\eqref{eq:u} give
\begin{equation}
\resizebox{0.87\columnwidth}{!}{$\displaystyle
\begin{aligned}
\mathcal D_{0s}(f_{0s}c_s)&=-\ii f_{0s}\vect k\cdot\vect u_s,\\
-\mathcal D_{0s}\nabla_{\vect v}\cdot(f_{0s}\vect u_s)
&=+\ii f_{0s}\vect k\cdot\vect u_s
-\Omega_s(\vect E+\vect v_0\times\vect B)\cdot\nabla_{\vect v}f_{0s}.
\end{aligned}
$}
\label{eq:pushforward_proof}
\end{equation}
The first term on the second line comes from differentiating
$\ii\vect k\cdot\vect v_0$ with respect to velocity. The background field
rotates $\vect v_0$ and $\vect u_s$ together, so their rotation terms cancel
in the velocity divergence. Adding the two lines cancels the terms in
$\vect k\cdot\vect u_s$ and gives \eqref{eq:linear_vlasov}.

Let $\psi(\vect v)$ be a smooth function. If the integrals exist and the
boundary term vanishes, integration by parts in \eqref{eq:pushforward} gives
\begin{equation}
\int \psi\,\delta f_s\,\dd^3v
=\int f_{0s}\left(c_s\psi+\vect u_s\cdot\nabla_{\vect v}\psi\right)\dd^3v .
\label{eq:weak_deposition}
\end{equation}
Taking $\psi=1$ gives $\delta n_s$, and $\psi=Z_s v_x$ gives the $x$ component
of $\vect J_s$ in \eqref{eq:moments}. Only $\psi$ is differentiated, so
the same formulas apply to tabulated distributions.

\noindent\textit{Charge conservation.}
Equations~\eqref{eq:L}--\eqref{eq:xi} give $\dot c_s=\mathcal L_s c_s-\ii\vect k\cdot\vect u_s$.
Since $F_s$ is independent of gyrophase, the integral of
$F_s\partial_\phi c_s$ over one full turn vanishes. Thus
\begin{equation}
\begin{aligned}
Z_s\frac{\dd\,\delta n_s}{\dd t}
&=-\ii\vect k\cdot Z_s\eta_s\int F_s(\vect u_s+\vect v_0 c_s)\,\dd^3v\\
&=-\ii\vect k\cdot\vect J_s.
\end{aligned}
\end{equation}
Summing over species gives $\dot\rho+\ii\vect k\cdot\vect J=0$.
Taking the divergence of \eqref{eq:maxwell} then shows that
$\ii\vect k\cdot\vect E-C^2\rho$ and $\vect k\cdot\vect B$ stay zero
if they vanish initially.

\noindent\textit{Cold-plasma limit.}
For a transverse wave in a cold plasma at rest, take
$\vect k=k\Ez$ ($k=|\vect k|$) and time dependence $e^{-\ii\omega_r t}$
as in \eqref{eq:convention}. For the circular components
$E_\sigma=E_x+\ii\sigma E_y$ and $u_{s\sigma}=u_{sx}+\ii\sigma u_{sy}$
($\sigma=\pm1$), \eqref{eq:u} gives
$-\ii(\omega_r-\sigma\Omega_s)u_{s\sigma}=\Omega_s E_\sigma$.
Using $\vect J_s=Z_s\eta_s\vect u_s$ in \eqref{eq:maxwell} yields
\begin{equation}
\left(\frac{Ck}{\omega_r}\right)^2
=1-\sum_s\frac{C^2Z_s^2\eta_s}{\mu_s\omega_r(\omega_r-\sigma\Omega_s)} .
\label{eq:cold_circular}
\end{equation}

\section{Wave excitation and Gauss's law}\label{app:timeintegration}

To excite growth, BO-IVP starts with transverse fields or displaces
particles to supply the charge required by a longitudinal electric field.

To measure damping, we drive an initially unperturbed plasma and then
let the waves decay freely. A transverse current adds no charge because
its divergence vanishes. A longitudinal current can leave charge behind
when it stops. We avoid this by prescribing the applied electric field
\begin{equation}
\vect P(t)=P_*\sin^2(\pi t/T_*)\,e^{-\ii\omega_*t}\vect e_*,
\qquad 0<t<T_* ,
\label{eq:primitive}
\end{equation}
and setting $\vect P=0$ otherwise. Here $P_*$ is the peak amplitude,
$\omega_*$ the carrier frequency, $T_*=32\,\Omega_\mathrm{ref}^{-1}$ the
duration, and $\vect e_*$ the unit polarization vector ($\vect k/|\vect k|$
for a purely longitudinal pulse). By \eqref{eq:maxwell} and Gauss's law,
the associated external current and charge densities are
\begin{equation}
\vect J_\mathrm{ext}=-\dot{\vect P}/C^2,\qquad
\rho_\mathrm{ext}=\ii\vect k\cdot\vect P/C^2 .
\end{equation}

The particles feel the sum of the applied field and the plasma's own
field. In a step of length $h$ starting at $t_n$, the applied field changes by
$\Delta\vect P_i=\vect P(t_{n,i})-\vect P(t_n)$ at the two times
$t_{n,1}=t_n+ah$ and $t_{n,2}=t_n+h$ in \eqref{eq:sdirk}.
The first stage adds $\Delta\vect P_1$. The second stage already includes
the first stage with weight $r=(1-a)/a$, so it adds only
$\Delta\vect P_2-r\Delta\vect P_1$. Here $a=1-1/\sqrt{2}$.

By charge conservation (\ref{app:consistency}), the total electric field
$\vect E_{n,i}$ and plasma charge density $\rho_{n,i}$ at stage $i=1,2$ satisfy
\begin{equation}
\ii\vect k\cdot[\vect E_{n,i}-\vect P(t_{n,i})]=C^2\rho_{n,i}.
\label{eq:source_constraint}
\end{equation}
When $\vect P$ vanishes, only the plasma's own charge perturbation remains.

\section{Mode identification and polarization comparison}\label{app:signal}

When two waves contribute to the same field component, changes in their
relative phase or amplitude help us separate them.

Let $\vect q_n$ be sample $n$ of the scaled fields, current, and densities
in Section~\ref{sec:extraction}. We fit the first $80\%$ of each window (samples
$0$ to $N_\mathrm{fit}-1$). Each column $\vect h_n$ groups eight samples
spaced $\ell$ intervals apart,
\begin{equation}
\begin{gathered}
\vect h_n=(\vect q_n^\mathsf{T},\vect q_{n+\ell}^\mathsf{T},\ldots,
\vect q_{n+7\ell}^\mathsf{T})^\mathsf{T},\\
\ell=\max(1,\lfloor N_\mathrm{fit}/32\rfloor).
\end{gathered}
\label{eq:hankel}
\end{equation}
where $\mathsf T$ denotes transpose and $\lfloor\cdot\rfloor$ rounds down.
In \eqref{eq:dmd_main}, shifting all $K$ columns of $H_0$ by one sample gives $H_1$,
\begin{equation}
\begin{gathered}
H_0=[\vect h_0,\ldots,\vect h_{K-1}],\qquad
H_1=[\vect h_1,\ldots,\vect h_K],\\
K=N_\mathrm{fit}-7\ell-1 .
\end{gathered}
\end{equation}
We allow $1\%$ error in fitting the signals together and $2\%$ in predicting
the remaining $20\%$. Neither limit bounds the frequency error of a single wave.

For growth over a time $T$, we compare the intervals $[T/3,2T/3]$,
$[T/2,5T/6]$, and $[2T/3,T]$. For damping, we compare early and late
free decay. We repeat the fit with up to 24, 32, 48, or 64 singular values
in \eqref{eq:dmd_main}, discarding values below $10^{-8}$, $10^{-10}$, or
$10^{-12}$ times the largest.

The same wave should have similar frequency, growth or damping rate,
and polarization in both fits. We restore the complex field amplitudes
$\vect E$ and $\vect B$ and form $\widetilde{\vect f}=(\vect E/C,\vect B)^\mathsf{T}$.
The nonzero vectors $\widetilde{\vect f}_1$ and $\widetilde{\vect f}_2$ from the two fits have polarization overlap
\begin{equation}
P=\frac{|\widetilde{\vect f}_1^\dagger\widetilde{\vect f}_2|}
{\norm{\widetilde{\vect f}_1}\norm{\widetilde{\vect f}_2}}\in[0,1].
\label{eq:pol_overlap}
\end{equation}
Here $\dagger$ denotes conjugate transpose and $\norm{\cdot}$ the Euclidean norm.
Identical polarizations give $P=1$ regardless of amplitude or overall phase.
The default thresholds are $P\ge0.95$ across time windows at fixed $\vect k$
and $P\ge0.80$ for tracking a branch between neighboring wavenumbers.

\bibliography{references}

@book{Stix1992,
  author = {Stix, T. H.},
  title = {{Waves in Plasmas}},
  publisher = {American Institute of Physics},
  address = {New York},
  year = {1992}
}

@book{Swanson2003,
  author = {Swanson, D. G.},
  title = {{Plasma Waves}},
  publisher = {Institute of Physics Publishing},
  address = {Bristol},
  year = {2003},
  edition = {2nd}
}

@article{Briand2009,
  author = {Briand, C.},
  title = {{Plasma waves above the ion cyclotron frequency in the solar wind: a review on observations}},
  journal = {Nonlin. Processes Geophys.},
  volume = {16},
  number = {2},
  year = {2009},
  pages = {319--329},
  doi = {10.5194/npg-16-319-2009}
}

@article{Gekelman2011,
  author = {Gekelman, W. and Vincena, S. and Van Compernolle, B. and Morales, G. J. and Maggs, J. E. and Pribyl, P. and Carter, T. A.},
  title = {{The many faces of shear Alfv\'en waves}},
  journal = {Phys. Plasmas},
  volume = {18},
  number = {5},
  year = {2011},
  pages = {055501},
  doi = {10.1063/1.3592210}
}

@article{Kennel1966,
  author = {Kennel, C. F. and Engelmann, F.},
  title = {{Velocity space diffusion from weak plasma turbulence in a magnetic field}},
  journal = {Phys. Fluids},
  volume = {9},
  number = {12},
  year = {1966},
  pages = {2377--2388},
  doi = {10.1063/1.1761629}
}

@article{Horne2005,
  author = {Horne, R. B. and Thorne, R. M. and Shprits, Y. Y. and Meredith, N. P. and Glauert, S. A. and Smith, A. J. and Kanekal, S. G. and Baker, D. N. and Engebretson, M. J. and Posch, J. L. and Spasojevic, M. and Inan, U. S. and Pickett, J. S. and Decreau, P. M. E.},
  title = {{Wave acceleration of electrons in the Van Allen radiation belts}},
  journal = {Nature},
  volume = {437},
  year = {2005},
  pages = {227--230},
  doi = {10.1038/nature03939}
}

@article{Marsch2006LRSP,
  author = {Marsch, E.},
  title = {{Kinetic physics of the solar corona and solar wind}},
  journal = {Living Rev. Solar Phys.},
  volume = {3},
  number = {1},
  year = {2006},
  pages = {1},
  doi = {10.12942/lrsp-2006-1}
}

@article{Zhao2022ApJ,
  author = {Zhao, J. and Lee, L. and Xie, H. and Yao, Y. and Wu, D. and Voitenko, Y. and Pierrard, V.},
  title = {{Quantifying Wave--Particle Interactions in Collisionless Plasmas: Theory and Its Application to the Alfv\'en-mode Wave}},
  journal = {Astrophys. J.},
  volume = {930},
  number = {1},
  year = {2022},
  pages = {95},
  doi = {10.3847/1538-4357/ac59b7}
}

@book{Gary1993,
  author = {Gary, S. P.},
  title = {{Theory of Space Plasma Microinstabilities}},
  publisher = {Cambridge University Press},
  address = {Cambridge},
  year = {1993},
  doi = {10.1017/CBO9780511551512}
}

@article{Sun2019,
  author = {Sun, H. and Zhao, J. and Xie, H. and Wu, D.},
  title = {{On kinetic instabilities driven by ion temperature anisotropy and differential flow in the solar wind}},
  journal = {Astrophys. J.},
  volume = {884},
  number = {1},
  year = {2019},
  pages = {44},
  doi = {10.3847/1538-4357/ab3dad}
}

@article{Sun2020,
  author = {Sun, H. and Zhao, J. and Liu, W. and Xie, H. and Wu, D.},
  title = {{Electron temperature anisotropy and electron beam constraints from electron kinetic instabilities in the solar wind}},
  journal = {Astrophys. J.},
  volume = {902},
  number = {1},
  year = {2020},
  pages = {59},
  doi = {10.3847/1538-4357/abb3ca}
}

@article{Verniero2022,
  author = {Verniero, J. L. and Chandran, B. D. G. and Larson, D. E. and Paulson, K. and Alterman, B. L. and Badman, S. and Bale, S. D. and Bonnell, J. W. and Bowen, T. A. and Dudok de Wit, T. and Kasper, J. C. and Klein, K. G. and Lichko, E. and Livi, R. and McManus, M. D. and Rahmati, A. and Verscharen, D. and Walters, J. and Whittlesey, P. L.},
  title = {{Strong perpendicular velocity-space diffusion in proton beams observed by Parker Solar Probe}},
  journal = {Astrophys. J.},
  volume = {924},
  number = {2},
  year = {2022},
  pages = {112},
  doi = {10.3847/1538-4357/ac36d5}
}

@article{Verscharen2018ALPS,
  author = {Verscharen, D. and Klein, K. G. and Chandran, B. D. G. and Stevens, M. L. and Salem, C. S. and Bale, S. D.},
  title = {{{ALPS}: the arbitrary linear plasma solver}},
  journal = {J. Plasma Phys.},
  volume = {84},
  number = {4},
  year = {2018},
  pages = {905840403},
  doi = {10.1017/S0022377818000739}
}

@article{Klein2025ALPS,
  author = {Klein, K. G. and Verscharen, D.},
  title = {{The dielectric response of plasmas with arbitrary gyrotropic velocity distributions}},
  journal = {Phys. Plasmas},
  volume = {32},
  number = {9},
  year = {2025},
  pages = {092104},
  doi = {10.1063/5.0286477}
}

@article{Xie2025BOArbitrary,
  author = {Xie, H.},
  title = {{Efficient framework for solving plasma waves with arbitrary distributions}},
  journal = {Phys. Plasmas},
  volume = {32},
  number = {6},
  year = {2025},
  pages = {060702},
  doi = {10.1063/5.0275307}
}

@techreport{Ronnmark1982WHAMP,
  author = {R\"onnmark, K.},
  title = {{{WHAMP} -- Waves in homogeneous, anisotropic, multicomponent plasmas}},
  institution = {Kiruna Geophysical Institute},
  type = {Report},
  number = {179},
  year = {1982}
}

@article{Astfalk2015DSHARK,
  author = {Astfalk, P. and G\"orler, T. and Jenko, F.},
  title = {{DSHARK: A dispersion relation solver for obliquely propagating waves in bi-kappa-distributed plasmas}},
  journal = {J. Geophys. Res. Space Phys.},
  volume = {120},
  year = {2015},
  pages = {7107--7120},
  doi = {10.1002/2015JA021507}
}

@article{Sugiyama2015KUPDAP,
  author = {Sugiyama, H. and Singh, S. and Omura, Y. and Shoji, M. and Nunn, D. and Summers, D.},
  title = {{Electromagnetic ion cyclotron waves in the Earth's magnetosphere with a kappa-Maxwellian particle distribution}},
  journal = {J. Geophys. Res. Space Phys.},
  volume = {120},
  year = {2015},
  pages = {8426--8439},
  doi = {10.1002/2015JA021346}
}

@article{Verscharen2018NHDS,
  author = {Verscharen, D. and Chandran, B. D. G.},
  title = {{{NHDS}: The New Hampshire Dispersion Relation Solver}},
  journal = {Res. Notes AAS},
  volume = {2},
  number = {2},
  year = {2018},
  pages = {13},
  doi = {10.3847/2515-5172/aabfe3}
}

@article{Xie2016PDRK,
  author = {Xie, H. and Xiao, Y.},
  title = {{{PDRK}: A general kinetic dispersion relation solver for magnetized plasma}},
  journal = {Plasma Sci. Technol.},
  volume = {18},
  number = {2},
  year = {2016},
  pages = {97--107},
  doi = {10.1088/1009-0630/18/2/01}
}

@article{Xie2019BO,
  author = {Xie, H.-s.},
  title = {{{BO}: A unified tool for plasma waves and instabilities analysis}},
  journal = {Comput. Phys. Commun.},
  volume = {244},
  year = {2019},
  pages = {343--371},
  doi = {10.1016/j.cpc.2019.06.014}
}

@article{Lopez2021DISK,
  author = {L\'opez, R. A. and Shaaban, S. M. and Lazar, M.},
  title = {{General dispersion properties of magnetized plasmas with drifting bi-Kappa distributions. DIS-K: Dispersion Solver for Kappa Plasmas}},
  journal = {J. Plasma Phys.},
  volume = {87},
  number = {3},
  year = {2021},
  pages = {905870310},
  doi = {10.1017/S0022377821000593}
}

@article{Klein2025PLUME,
  author = {Klein, K. G. and Howes, G. G. and Brown, C. R.},
  title = {{PLUME: Plasma in a Linear Uniform Magnetized Environment}},
  journal = {Res. Notes AAS},
  volume = {9},
  number = {4},
  year = {2025},
  pages = {102},
  doi = {10.3847/2515-5172/add1c2}
}

@article{Bai2025BOKM,
  author = {Bai, W. and Xie, H. and Wu, C. and Pu, Y. and Yu, P.},
  title = {{BO-KM: A comprehensive solver for dispersion relation of obliquely propagating waves in magnetized multi-species plasma with anisotropic drift kappa-Maxwellian distribution}},
  journal = {Comput. Phys. Commun.},
  volume = {307},
  year = {2025},
  pages = {109434},
  doi = {10.1016/j.cpc.2024.109434}
}

@article{Bai2026BOPBK,
  author = {Bai, W. and Xie, H.},
  title = {{BO-PBK: A new solver for dispersion relations of obliquely propagating waves in multi-species plasmas with anisotropic loss-cone drift product-bi-kappa distributions}},
  journal = {Comput. Phys. Commun.},
  volume = {327},
  year = {2026},
  pages = {110281},
  doi = {10.1016/j.cpc.2026.110281}
}

@article{Astfalk2017LEOPARD,
  author = {Astfalk, P. and Jenko, F.},
  title = {{{LEOPARD}: A grid-based dispersion relation solver for arbitrary gyrotropic distributions}},
  journal = {J. Geophys. Res. Space Phys.},
  volume = {122},
  number = {1},
  year = {2017},
  pages = {89--101},
  doi = {10.1002/2016JA023522}
}

@misc{Guo2026ALPSBO,
  author = {Guo, X. and Xie, H. and Klein, K. G. and Verscharen, D. and Shi, C. and Zhao, J.},
  title = {{Plasma instabilities in arbitrary distributions: Comparison between {ALPS} and {BO}}},
  howpublished = {\href{https://arxiv.org/abs/2606.14439}{arXiv:2606.14439}},
  year = {2026}
}

@misc{Xie2026Lagrangian,
  author = {Xie, H. and Zhao, J.},
  title = {{Landau damping beyond smooth velocity distributions: A dispersion-free {Lagrangian} time-domain framework}},
  howpublished = {\href{https://arxiv.org/abs/2609.17938}{arXiv:2609.17938}},
  year = {2026}
}

@article{Dawson1983PIC,
  author = {Dawson, J. M.},
  title = {{Particle simulation of plasmas}},
  journal = {Rev. Mod. Phys.},
  volume = {55},
  number = {2},
  year = {1983},
  pages = {403--447},
  doi = {10.1103/RevModPhys.55.403}
}

@article{Cheng1976Vlasov,
  author = {Cheng, C. Z. and Knorr, G.},
  title = {{The integration of the {Vlasov} equation in configuration space}},
  journal = {J. Comput. Phys.},
  volume = {22},
  number = {3},
  year = {1976},
  pages = {330--351},
  doi = {10.1016/0021-9991(76)90053-X}
}

@article{Low1958Lagrangian,
  author = {Low, F. E.},
  title = {{A {Lagrangian} formulation of the {Boltzmann--Vlasov} equation for plasmas}},
  journal = {Proc. R. Soc. Lond. A},
  volume = {248},
  number = {1253},
  year = {1958},
  pages = {282--287},
  doi = {10.1098/rspa.1958.0244}
}

@article{Alexander1977DIRK,
  author = {Alexander, R.},
  title = {{Diagonally implicit {Runge--Kutta} methods for stiff {O.D.E.'s}}},
  journal = {SIAM J. Numer. Anal.},
  volume = {14},
  number = {6},
  year = {1977},
  pages = {1006--1021},
  doi = {10.1137/0714068}
}

@article{Sherman1950,
  author = {Sherman, J. and Morrison, W. J.},
  title = {{Adjustment of an inverse matrix corresponding to a change in one element of a given matrix}},
  journal = {Ann. Math. Statist.},
  volume = {21},
  number = {1},
  year = {1950},
  pages = {124--127},
  doi = {10.1214/aoms/1177729893}
}

@article{Summers1991Kappa,
  author = {Summers, D. and Thorne, R. M.},
  title = {{The modified plasma dispersion function}},
  journal = {Phys. Fluids B},
  volume = {3},
  number = {8},
  year = {1991},
  pages = {1835--1847},
  doi = {10.1063/1.859653}
}

@article{Zhao2020MMS,
  author = {Zhao, J. and Wang, T. and Graham, D. B. and He, J. and Liu, W. and Dunlop, M. W. and Wu, D.},
  title = {{Identification of the nature of electromagnetic waves near the proton-cyclotron frequency in solar-terrestrial plasmas}},
  journal = {Astrophys. J.},
  volume = {890},
  number = {1},
  year = {2020},
  pages = {17},
  doi = {10.3847/1538-4357/ab672f}
}

@dataset{Gershman2022MMS1DIS,
  author = {Gershman, Daniel J. and Giles, Barbara L. and Pollock, Craig J. and
            Moore, Thomas E. and Burch, James L.},
  title = {{MMS 1 Fast Plasma Investigation, Dual Ion Spectrometer (FPI, DIS)
            Instrument Distributions, Level 2 (L2), Burst Mode, 0.15 s Data}},
  year = {2022},
  url = {https://doi.org/10.48322/dq1y-nf73},
  note = {{Laboratory for Atmospheric and Space Physics and Space Physics Data Facility}
          (accessed 16 December 2026)}
}

\end{document}